\documentclass[journal=jctcce,manuscript=article]{achemso}
\setkeys{acs}{maxauthors=10,articletitle=true,etalmode=truncate}

\usepackage{amsmath}
\usepackage{amssymb}
\usepackage{bm}
\usepackage{braket}
\usepackage[version=4]{mhchem}

\usepackage{booktabs}
\usepackage{xcolor}
\usepackage{silence} 
\usepackage{microtype} 
\usepackage{hyperref}
\usepackage{xurl} 
\usepackage{cleveref}

\DeclareMathOperator{\tr}{Tr}
\newcommand{\otr}{\texttt{OpenTrustRegion}}
\newcommand*\Eh{\ensuremath{\textrm{E}_\textrm{h}}}
\newcommand*\ArCrCrAr{Ar$'$CrCrAr$'$}
\newcommand*\citeref[1]{Ref.~\citenum{#1}}

\author{Jonas Greiner}
\email{jongr@dtu.dk}
\affiliation[dtu]{DTU Chemistry, Technical University of Denmark\\Kemitorvet Bldg. 206, 2800 Kgs. Lyngby, Denmark}
\author{Janus J. Eriksen}
\email{janus@dtu.dk}
\affiliation[dtu]{DTU Chemistry, Technical University of Denmark\\Kemitorvet Bldg. 206, 2800 Kgs. Lyngby, Denmark}

\title{MS-SR1: Self-Consistent Field Optimization with Second-Order Robustness at First-Order Cost}

\begin{document}

\begin{abstract}
Self-consistent field (SCF) calculations in Hartree--Fock and Kohn--Sham density functional theory underpin practically all of quantum chemistry, yet the standard accelerator---direct inversion in the iterative subspace (DIIS)---can stagnate, oscillate, or even converge silently onto saddle points instead of stable minima.
Second-order trust region methods avoid these failures but remain inherently expensive.
The augmented Roothaan--Hall (ARH) method learns the electronic Hessian from the SCF history at first-order cost, but its asymmetric approximation voids the guarantees of trust region optimization.
To overcome these difficulties, the present work introduces a multisecant symmetric rank-one quasi-Newton update for SCF theory---MS-SR1---which takes the form of a Nystr{\"o}m approximation of the Coulomb and exchange kernels: exact along every sampled direction and never exceeding their true curvature elsewhere.
Within a trust region framework, MS-SR1 delivers the robustness of second-order methods at first-order cost.
When converged tightly, its history samples the negative curvature itself, thus rendering a subsequent stability analysis on the solution redundant.
On difficult transition-metal and actinide systems, MS-SR1 is the most efficient method tested, about $10\%$ cheaper than our implementation of the ARH method, itself an improvement of more than $40\%$ over the original formulation.
In applications to a selection of larger organic and inorganic molecules, MS-SR1 reaches a genuine minimum in every calculation, and never at a higher cost than DIIS, which, alongside four popular convergence aids, reaches saddle points or fails to converge in almost half of these.
Given its reliability, favorable cost, and availability in our open-source {\otr} library, we recommend MS-SR1 as a new community default for SCF calculations.
\end{abstract}

\vspace{1cm}
\begin{figure}[ht]
    \centering
    \includegraphics[width=0.7\linewidth]{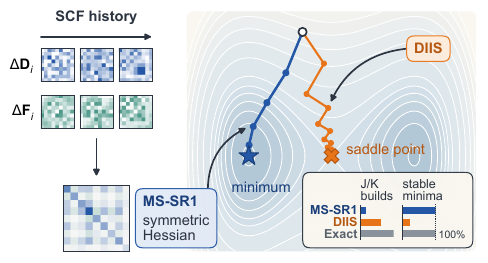}
    \caption*{TOC graphic}
\end{figure}

\newpage

\section{Introduction}\label{intro_sect}

The self-consistent field (SCF) procedure is the first step of nearly every quantum-chemical calculation~\cite{Lehtola2020}, as the foundation for both Hartree--Fock~\cite{Fock1930, Slater1930, Roothaan1951, Hall1951} (HF) and Kohn--Sham density functional theory~\cite{Hohenberg1964, Kohn1965} (KS-DFT) as well as the plethora of correlated methods that are built upon these mean-field methods.
The standard accelerator of SCF---the direct inversion in the iterative subspace~\cite{Pulay1980,Pulay1982} (DIIS) method---is fast {\textit{when it works}}.
That is, when initiated far off the solution, DIIS is known to more often than not stagnate, oscillate, or even falsely converge onto saddle points~\cite{Thoegersen2004a, Woods2019}, with the primary culprit being the lack of a direct link to the underlying energy minimization problem.
Converged SCF solutions, which happen to correspond to saddle points on the optimization surface~\cite{Neese2025}, may look and appear like any other, but every property computed from these will inherit an error in the absence of a subsequent stability analysis~\cite{Seeger1977, Bauernschmitt1996}.\\

Second-order methods instead minimize the energy directly using the electronic Hessian~\cite{Douady1980, Bacskay1981, Helgaker2000}. Within a region of trust, such methods converge to genuine minima~\cite{Conn2000}, as exploited early on in restricted-step multiconfigurational SCF~\cite{Jorgensen1983, Jensen1986} (MCSCF) and more recently in standard, single-reference SCF~\cite{Sun2016, Nottoli2021a, HelmichParis2021, Greiner2026}.
This guarantee, however, comes at a price, given that every linear transformation with the exact electronic Hessian costs as much as a Fock matrix build.
So-called quasi-Newton updates avoid this cost by building an approximation to the Hessian from the gradients of previous iterations~\cite{HeadGordon1988,Fischer1992, Chaban1997, Neese2000,VanVoorhis2002}.
The augmented Roothaan--Hall (ARH) update instead learns the Hessian from the history of density and Fock matrices produced throughout the SCF iterations, thereby approximating a second-order, trust region-based optimization at the mere cost of a first-order method~\cite{Hoest2008}.
Operating on the manifold of orbital rotations, ARH has been found to be considerably more robust than DIIS, converging to a minimum also in cases where DIIS diverges or converges to a saddle point~\cite{Hoest2008a}.
Following its introduction, ARH has been extended to allow for both unrestricted and nuclear-electronic references~\cite{Feldmann2023}, grand-canonical ensemble~\cite{Zhang2026a}, and two-component relativistic references~\cite{Holzer2026}.
In applications to restricted open-shell references, ARH has moreover been demonstrated to converge in far fewer iterations than the limited-memory Broyden--Fletcher--Goldfarb--Shanno~\cite{Nocedal1980, Liu1989} (L-BFGS) update applied to the orbital rotation parameters~\cite{Zhang2026}.
Since a diagonalization of the full Fock matrix is avoided, ARH may further be formulated directly in a sparse basis of orthogonal atomic orbitals (OAOs), thus offering a promising path towards linear-scaling SCF~\cite{Salek2007}.\\

The ARH update, however, approximates the parent symmetric electronic Hessian by an asymmetric one.
In the case of HF, the Fock matrix responds linearly to changes in the density matrix, and, in the case of KS-DFT, so do its Coulomb and exact exchange parts, with only the exchange-correlation ($xc$) potential responding non-linearly.
For the linear responses, density matrix differences, $\mathbf{S}$, and corresponding Fock matrix differences, $\mathbf{Y}$, which take the place of the steps and gradient differences of standard quasi-Newton updates, satisfy the symmetry condition $\mathbf{S}^\dagger\mathbf{Y}=\mathbf{Y}^\dagger\mathbf{S}$ exactly.
The asymmetric multisecant Broyden update of ARH nevertheless departs from standard quasi-Newton practices, in which the Hessian approximation is symmetric on par with the exact Hessian it is meant to substitute~\cite{Nocedal2006}, and approximate orbital Hessians that become symmetric only at the point of convergence were identified as inherently deficient rather early on in applications to second-order MCSCF~\cite{Werner1980, Siegbahn1981}.\\

The asymmetry has three main consequences.
First, most established solvers for the trust region subproblem presuppose a symmetric Hessian~\cite{Lanczos1950,Lengsfield1980,Steihaug1983,Jensen1984,Gould1999}.
Second, the optimality conditions of the trust region subproblem, which collectively guarantee convergence to points with a vanishing gradient and a positive semidefinite Hessian~\cite{Sorensen1982, More1983}, are formally established for symmetric Hessians only, and so is the general theory of quasi-Newton trust region methods, such as the superlinear convergence of the symmetric rank-one (SR1) update~\cite{Byrd1996}.
Third, an asymmetric Hessian is not the second derivative of any energy: its eigenvalues may, in theory at least, become complex, with the implication that its spectrum can no longer distinguish true minima from saddle points and cannot represent the instability modes probed by an SCF stability analysis~\cite{Thouless1960, Cizek1967}.
As such, this issue is reminiscent of that encountered in coupled cluster (CC) theory where the non-Hermitian Jacobian matrix can produce nonphysical complex excitation energies near conical intersections between states of the same symmetry~\cite{Koehn2007, Kjoenstad2017}.\\

In the course of the present study, we show that these deficiencies can all be effectively removed without sacrificing any of the traits that have made ARH both formally and practically attractive.
Since the HF energy and the Coulomb and exact exchange part of the KS-DFT energy are quadratic in the density matrix, both symmetry and the so-called multisecant conditions, $\mathcal{B}\mathbf{S}=\mathbf{Y}$, i.e., the exact reproduction of the sampled responses by an approximation, $\mathcal{B}$, to the Fock response, are compatible for these contributions.
For a general objective function, in contrast, a symmetric update that satisfies all multisecant conditions usually does not exist, and the established update schemes proposed in the field of numerical optimization therefore either perturb the sampled responses until one does~\cite{Schnabel1983}, or satisfy these conditions only in an approximate manner~\cite{Burdakov1983, Burdakov2002, Gratton2015, Boutet2020, Scieur2021, Boutet2022, Lee2024, Lee2025}.
The compatibility of the Coulomb and exchange parts alone, however, does not imply that a symmetrization of ARH is necessarily  straightforward.
The natural symmetric updates, a na{\"i}vely symmetrized version of ARH and the so-called multisecant Powell symmetric Broyden (MS-PSB) update~\cite{Powell1970}, both double the rank of the approximation while being susceptible to spurious negative eigenvalues, whereas a multisecant subspace-projected (MS-SP) variant will avoid these issues, although at the expense of discarding parts of the sampled information.\\

As a means to resolve all of these compromises, we here propose a new and powerful SCF method formulated around a multisecant form of the SR1 update~\cite{Broyden1967, Murtagh1970, Davidon1991}.
This form was first discussed in numerical optimization~\cite{Schnabel1983}, where it was nonetheless judged less suitable than a sequence of standard SR1 updates as it is not symmetric for a general objective function~\cite{Byrd1994}.
For the Coulomb and exchange responses in SCF, however, it {\textit{is}} symmetric by construction, and we will herein refer to the resulting update scheme in the context of general orbital optimization as the {\textbf{MS-SR1 method}}.
As we will demonstrate, the MS-SR1 update reproduces the sampled responses exactly and has the same inertia as the sampled curvature, i.e., the same number of positive and negative eigenvalues.
Fitted separately to the Coulomb and exchange responses, we will discuss how MS-SR1 becomes a Nystr{\"o}m approximation of each kernel~\cite{Nystroem1930, Williams2000}, the same construction that acts as the base for Cholesky decompositions and density fitting of two-electron repulsion integrals~\cite{Aquilante2017, Pedersen2024}, thus making it bounded by those exact kernels.
As a result, any negative curvature that the separate fits introduce will never exceed that of the exact exchange, which, as the Coulomb kernel is positive semidefinite, is the only source of negative curvature in these two responses.
Importantly, MS-SR1 thus treats HF and KS-DFT on par: for the latter, the Coulomb and exact exchange responses keep their exact, bounded descriptions, and only the remainder from the non-linear $xc$ potential, which may carry negative curvature of its own, will require a separate update, for which we suggest an effective skipping criterion and a trust region-based window on its history as safeguards.\\

To contrast MS-SR1 and other symmetric updates with native ARH on an equal footing, we employ a newly developed implementation of a rigorous trust region solver that determines the level shift directly from the Newton equations, treats the so-called hard case explicitly, and is applicable---without any modification---to asymmetric as well as standard symmetric Hessians (\Cref{sec:trust_region_solver}).
However, even a symmetric Hessian approximation cannot guarantee convergence onto a minimum by itself.
Built exclusively from the directions already visited, it carries no curvature along a direction that the optimization has never sampled, and a downhill direction of this kind can thus only be detected once the history overlaps with it.
A loosely converged solution will necessarily need to be subjected to an internal stability analysis against the exact Hessian, whereas a tightly converged one may avoid this additional step if the history becomes capable of sampling the negative curvature itself (cf. \Cref{sec:precision}).
This stands in contrast to the original ARH work~\cite{Hoest2008a}, which deemed a check on the stability unnecessary, but is in line with the general observation that an approximate Hessian need not contain enough information to make the trust region reliable in all possible directions~\cite{Helgaker1992}.\\

In the present work, we are proposing to use the converged quasi-Newton Hessian approximation to precondition the Davidson eigensolver of the stability analysis (\Cref{sec:stability})~\cite{Davidson1975}, thus reusing the curvature already sampled during the optimization in the search for an instability.
This is, to the best of our knowledge, a novel use of a history-based Hessian approximation for this specific purpose.
The solver and all updates discussed in the course of the present work have been implemented in our open-source library \otr{}~\cite{Greiner2026}, which guarantees that convergence onto saddle points is entirely avoided when using an exact orbital Hessian.
In the following, we will refer to the complete SCF optimization, i.e., the use of an update or the exact Hessian within the solver---optionally followed, in the case of the former class, by a stability analysis with possible saddle escape---as a {\textit{method}}, while we reserve the term {\textit{model}} for the quadratic model of the energy within a region of trust.\\

The present study reports our implementations of the following four symmetric updates: symmetrized ARH, MS-PSB, MS-SP, and MS-SR1. We will numerically compare these alongside our implementation of ARH with reference applications that use ({\textit{i}}) an exact Hessian, ({\textit{ii}}) the original formulation of ARH by H{\o}st {\textit{et al.}}~\cite{Hoest2008}, and ({\textit{iii}}) DIIS on a benchmark of challenging transition-metal and actinide compounds at the level of HF and with both pure, hybrid, and range-separated $xc$ density functionals (\Cref{sec:efficiency,sec:reliability}). These results further demonstrate how the affordability of MS-SR1 generally allows for SCF calculations to be converged so tightly that subsequent stability checks become redundant, at an even lower cost than that of a corresponding calculation with a looser convergence threshold followed by one such check on the solution.
As such, given how this is exactly how orbital optimizations are routinely performed in practice, calculations on a select set of spatially larger molecules next compare ARH and MS-SR1 with standard DIIS, coupled, however, with four widely used and popular convergence aids (\Cref{sec:scalability}).
Collectively, MS-SR1 turns out to be the most efficient method throughout our study.
Provided that calculations are converged tightly, it reaches a minimum in every single calculation, whereas the DIIS variants all yield saddle points or fail to converge in close to half of those on the larger molecules.
MS-SR1 thus combines the robustness of second-order optimization with the cost of a native first-order method, and we recommend it within a trust region framework as a new default for SCF calculations going forward.
Our open-source implementation in the \otr{} library is designed to facilitate such a transition away from DIIS in general SCF codes, regardless of the programming language used in these and promoted by a permissive MPL--$2.0$ license.

\section{Theory}\label{sec:theory}

We begin by partitioning the exact orbital Hessian into a low-cost static part and an expensive response part (\Cref{sec:mo_derivation}), before approximating the latter from the SCF history, identifying ARH as a multisecant Broyden update, and deriving a hierarchy of symmetric updates that leads to MS-SR1 in \Cref{sec:multisecant}.
Through \Cref{sec:hierarchy}, we limit our focus to HF and the linear part of KS-DFT, for which the Fock matrix responds linearly to the density matrix, with \Cref{sec:nonlinear} then extending the updates to the non-linear $xc$ contribution, while \Cref{sec:ms_sr1_inverse} completes the construction of MS-SR1. Finally, \Cref{sec:implementation} describes the exact inverse of the approximate Hessian, the trust region solver, tight convergence to minima, and the stability analysis.
Derivations and further details are provided in the Supporting Information (SI).

\subsection{Energy, Gradient, and Hessian}\label{sec:mo_derivation}\label{sec:commutator_superop}\label{sec:grad_hess}\label{sec:oao_transfer}

We follow the standard density matrix formulation of orbital optimization,\cite{Helgaker2000, Hoest2008} working with spin-resolved, symmetric, and idempotent one-particle density matrices, $\mathbf{D}^\sigma$, in an orthonormal basis under Frobenius inner products, $\braket{\mathbf{X}|\mathbf{Z}}=\sum_\sigma\tr(\mathbf{X}^{\sigma\dagger}\mathbf{Z}^\sigma)$ (cf. Section~S1 of the SI). In the following, $\mathbf{X}$ and $\mathbf{Z}$ denote arbitrary spin-resolved matrices and $\sigma,\tau\in\{\alpha,\beta\}$ the independent spin channels.
Orbital rotations will be generated by means of real antisymmetric matrices, $\bm{\kappa}^\sigma=-\bm{\kappa}^{\sigma\dagger}$, through
\begin{equation}\label{eq:rotation}
    \mathbf{D}^\sigma(\bm{\kappa}) = e^{-\bm{\kappa}^\sigma}\,\mathbf{D}^\sigma\,e^{\bm{\kappa}^\sigma} \ ,
\end{equation}
whereas all derivatives will be expressed through the commutator superoperator,
\begin{equation}\label{eq:comm_superop_def}
    \mathcal{C}^\sigma(\mathbf{X}^\sigma) \equiv \left[\mathbf{D}^\sigma,\mathbf{X}^\sigma\right] \ , \qquad \mathcal{C} \equiv \bigoplus_\sigma \mathcal{C}^\sigma \ ,
\end{equation}
which acts on each spin channel separately and is self-adjoint.
The operator keeps the occupied-virtual ($ov$) block, reverses the sign of the virtual-occupied ($vo$) block, and annihilates the $oo$ and $vv$ blocks, i.e., it projects onto the non-redundant rotations up to a sign, and its square is the orthogonal projector onto them (cf. Section~S2 of the SI).
In particular, the density response along a given direction, $\bm{\Delta}$, is then simply given as $\delta_{\bm{\Delta}}\mathbf{D}^\sigma=\mathcal{C}^\sigma(\bm{\Delta}^\sigma)$.\\

By denoting the core Hamiltonian as $\mathbf{h}$ and the two-electron superoperator as
\begin{equation}\label{eq:g_superop}
    \mathcal{G}^\sigma(\mathbf{X}) = \sum_\tau \left(\mathbf{J}(\mathbf{X}^\tau) - \delta_{\sigma\tau}\mathbf{K}(\mathbf{X}^\tau)\right) \ ,
\end{equation}
where $\mathbf{J}(\mathbf{X})$ and $\mathbf{K}(\mathbf{X})$ denote the Coulomb and exchange matrices of $\mathbf{X}$, respectively, the energy and Fock matrix of HF theory read as
\begin{align}
    E(\mathbf{D}) &= \sum_\sigma\left(\tr(\mathbf{h}\mathbf{D}^\sigma) + \tfrac12\tr\!\left(\mathcal{G}^\sigma(\mathbf{D})\mathbf{D}^\sigma\right)\right) \label{eq:energy} \\
    \mathbf{F}^\sigma &= \mathbf{h} + \mathcal{G}^\sigma(\mathbf{D}) \ . \label{eq:fock}
\end{align}
Two properties of $\mathcal{G}$ are fundamental to the derivations to follow (with details on how the theory is adapted to KS-DFT provided in \Cref{sec:nonlinear}): the $\mathcal{G}$ operator is exactly linear in $\mathbf{D}$, and the permutational symmetry of the two-electron repulsion integrals makes it self-adjoint,
\begin{equation}\label{eq:g_selfadjoint}
    \braket{\mathbf{X}|\mathcal{G}(\mathbf{Z})} = \braket{\mathcal{G}(\mathbf{X})|\mathbf{Z}} \ .
\end{equation}
Differentiating \Cref{eq:energy} with respect to the orbital rotation parameters now gives the gradient (Section~S3 of the SI),
\begin{equation}\label{eq:gradient}
    \bm{\xi}^{[1],\sigma} = n_s\,\mathcal{C}^\sigma(\mathbf{F}^\sigma) = n_s\left[\mathbf{D}^\sigma,\mathbf{F}^\sigma\right] \ ,
\end{equation}
where $n_s$ is the number of spin channels that one set of rotation parameters represents, i.e., $n_s=2$ for a restricted and $n_s=1$ for an unrestricted reference (cf. Section~S3 of the SI)~\cite{Pople1954}.
Differentiating \Cref{eq:gradient} once more splits the Hessian, $\bm{\xi}^{[2]}$, into a static term, $\bm{\xi}^{[2]}_\text{static}$ (Equation~(S14) of the SI), containing the second derivative of the density, and a response term that contains the corresponding change of the Fock matrix.
Now, since $\mathbf{F}^\sigma$ depends on $\mathbf{D}$ only through the linear $\mathcal{G}$, the response term becomes $\mathcal{C}\mathcal{G}\mathcal{C}$, and the exact Hessian reads as
\begin{equation}\label{eq:exact_hessian}
    \bm{\xi}^{[2]} = n_s\left(\bm{\xi}^{[2]}_\text{static} + \mathcal{C}\,\mathcal{G}\,\mathcal{C}\right) \ .
\end{equation}
Read from right to left, the response term maps a rotation, $\bm{\kappa}$, onto the density response it induces, $\mathcal{C}(\bm{\kappa})$, then onto the resulting change of the Fock matrix, $\mathcal{G}(\mathcal{C}(\bm{\kappa}))$, and finally projects this change back onto the non-redundant rotations, just as $\mathcal{C}$ turns the Fock matrix into the gradient in \Cref{eq:gradient}.
Two features of \Cref{eq:exact_hessian} are important to emphasize.
The static part is relatively inexpensive, requiring only the current Fock matrix, which is already available from the gradient.
The response part, on the other hand, is expensive, needing a Coulomb and exchange (J/K) build per trial vector, but may be approximated by replacing only $\mathcal{G}$ by a surrogate, $\mathcal{B}$, built from the optimization history.
The resulting approximation, $\mathcal{C}\mathcal{B}\mathcal{C}$, should reproduce the response sampled along that history as faithfully as possible.
Since $\mathcal{C}$ and $\mathcal{G}$ are both self-adjoint, the exact response part is symmetric, and so is any approximation with $\mathcal{B}=\mathcal{B}^\dagger$.
In addition, the curvature of $\mathcal{C}\mathcal{B}\mathcal{C}$ along any direction, $\mathbf{v}$, is simply that of $\mathcal{B}$ along $\mathcal{C}\mathbf{v}$, i.e., $\braket{\mathbf{v}|\mathcal{C}\mathcal{B}\mathcal{C}|\mathbf{v}}=\braket{\mathcal{C}\mathbf{v}|\mathcal{B}|\mathcal{C}\mathbf{v}}$, so that the outer factors of $\mathcal{C}$ introduce no curvature of their own.
Ideally, $\mathcal{B}$ should therefore also share the symmetry of $\mathcal{G}$, so that its eigenvalues are real and its inertia, i.e., its number of positive and negative eigenvalues, reflects the sampled curvature.
Constructing such approximations is the subject of \Cref{sec:multisecant}.\\

Since the derivations to follow use only the symmetry and idempotency of $\mathbf{D}^\sigma$, these hold in any orthonormal basis (Section~S4 of the SI), including an OAO basis obtained by traditional symmetric (L{\"o}wdin) orthogonalization~\cite{Loewdin1950}.
Beyond preserving matrix sparsity, the OAO basis remains fixed throughout the optimization so that density and Fock matrices from different iterations may be accumulated into one common frame.
In the molecular orbital (MO) basis, whose frame changes with every orbital update, the history is instead stored in the fixed AO basis and transformed to the current set of MOs following each such update.

\subsection{Multisecant Approximations to the Fock Response}\label{sec:multisecant}

\subsubsection{Exact Secant Pairs}\label{sec:secant_pairs}

In the course of an SCF optimization, individual Fock matrices will already have been constructed for a history of $m$ previous density matrices, $\{\mathbf{D}_i,\mathbf{F}_i\}_{i=1}^m$.
Defining differences relative to the current point, $\{\mathbf{D},\mathbf{F}\}$, as
\begin{equation}\label{eq:history_diffs}
\begin{aligned}
    \mathbf{S}_i &\equiv \Delta\mathbf{D}_i = \mathbf{D}_i - \mathbf{D} \\
    \mathbf{Y}_i &\equiv \Delta\mathbf{F}_i = \mathbf{F}_i - \mathbf{F} \ ,
\end{aligned}
\end{equation}
the core Hamiltonian cancels in $\mathbf{Y}_i$ and the exact linearity of $\mathcal{G}$ gives the exact secant relations:
\begin{equation}\label{eq:exact_secant}
    \mathcal{G}(\mathbf{S}_i) = \mathcal{G}(\mathbf{D}_i) - \mathcal{G}(\mathbf{D}) = \mathbf{Y}_i \ .
\end{equation}
We can conveniently formulate \Cref{eq:exact_secant} as $\mathcal{G}\ket{\mathbf{S}} = \ket{\mathbf{Y}}$ where $\ket{\mathbf{S}}=[\ket{\mathbf{S}_1},\ldots,\ket{\mathbf{S}_m}]$ and $\ket{\mathbf{Y}}=[\ket{\mathbf{Y}_1},\ldots,\ket{\mathbf{Y}_m}]$ collect the history as columns.
Two matrices of inner products appear throughout, namely, the Gram matrix (or metric) of the density history, $\mathbf{T}=\braket{\mathbf{S}|\mathbf{S}}$, and the curvature of the two-electron energy sampled along the history directions, $\mathbf{A}=\braket{\mathbf{S}|\mathbf{Y}}$.
Now, a symmetric surrogate, $\mathcal{B}$, that satisfies the {\textit{multisecant conditions}},
\begin{equation}\label{eq:multisecant}
    \mathcal{B}\ket{\mathbf{S}} = \ket{\mathbf{Y}} \ ,
\end{equation}
i.e., one that reproduces every sampled response exactly, exists if and only if $\mathbf{A}$ is symmetric~\cite{Schnabel1983}.
For the exact secant pairs of \Cref{eq:exact_secant}, this condition holds exactly and at no cost, since the self-adjointness of $\mathcal{G}$ (\Cref{eq:g_selfadjoint}) gives
\begin{equation}\label{eq:a_symmetric}
    A_{ik} = \braket{\mathbf{S}_i|\mathcal{G}(\mathbf{S}_k)} = \braket{\mathcal{G}(\mathbf{S}_i)|\mathbf{S}_k} = A_{ki} \ .
\end{equation}
The Coulomb and exchange responses to the density matrix are linear, so the secant pairs (\Cref{eq:exact_secant}) provided by these stay exact however far the optimization moves on, and every new pair will thus improve the approximation of $\mathcal{G}$, as represented by the surrogate, $\mathcal{B}$, through a further valid multisecant condition (\Cref{eq:multisecant}).
This stands in contrast to quasi-Newton schemes built directly on the rotation manifold.\cite{VanVoorhis2002, Slattery2024}
Since the pairs stay exact, every point at which the energy has already been evaluated, including rejected trial points, can moreover enter the history, such that those Fock matrices are reused at no extra cost.

\subsubsection{Augmented Roothaan--Hall}\label{sec:arh}

ARH approximates the action of $\mathcal{G}$ on the density response to a rotation, $\delta_{\bm{\kappa}}\mathbf{D}=\mathcal{C}(\bm{\kappa})$, in two steps~\cite{Hoest2008}.
First, the density response is expanded in its history,
\begin{equation}\label{eq:arh_projection}
    \delta_{\bm{\kappa}}\mathbf{D} \approx \sum_i c_i\,\mathbf{S}_i \ ,
\end{equation}
with a set of least-squares coefficients, $\mathbf{c}=\mathbf{T}^{-1}\braket{\mathbf{S}|\delta_{\bm{\kappa}}\mathbf{D}}$ (Section~S5 of the SI).
The exact responses of \Cref{eq:exact_secant} are then reused with those same coefficients,
\begin{equation}\label{eq:arh_reuse}
\mathcal{G}\left(\delta_{\bm{\kappa}}\mathbf{D}\right) \approx \sum_i c_i\,\mathbf{Y}_i \ .
\end{equation}
Inserting $\mathbf{c}$, this is equivalent to approximating $\mathcal{G}$ by the following surrogate operator:
\begin{equation}\label{eq:arh_operator}
    \mathcal{B}_\text{ARH} = \ket{\mathbf{Y}}\mathbf{T}^{-1}\bra{\mathbf{S}} \ .
\end{equation}
By construction, $\mathcal{B}_\text{ARH}\ket{\mathbf{S}}=\ket{\mathbf{Y}}$, so ARH satisfies the multisecant conditions (\Cref{eq:multisecant}) of all $m$ history pairs exactly and thus has a rank of at most $m$.
The surrogate is, however, not symmetric, i.e., $\mathcal{B}_\text{ARH}\neq\mathcal{B}_\text{ARH}^\dagger$, because $\ket{\mathbf{Y}}$ and $\bra{\mathbf{S}}$ are different sets of directions.\bibnote{\Cref{eq:history_diffs,eq:exact_secant,eq:arh_projection,eq:arh_reuse,eq:arh_operator} correspond, in the present notation, to Eqs.~(28)--(32) of \citeref{Hoest2008}, including the sign convention of \Cref{eq:history_diffs}.}
In the case of an unrestricted reference, for which each spin channel carries its own rotation parameters ($n_s=1$ in \Cref{eq:gradient}), we herein opt for a strategy where the history is split by the two spin channels, each getting assigned its own set of expansion coefficients, $\mathbf{c}^\sigma$, and the metric becoming block diagonal in the two spins.
The unrestricted implementation of ARH in {\texttt{LSDalton}}~\cite{LSDalton}---which, we note in passing, has not been explicitly detailed in the literature---instead treats both channels jointly, while the implementation outlined in Ref. \citenum{Feldmann2023} chose to operate in terms of the same split as we have here proposed, albeit with parts of the working equations deviating from those of the present work (cf. Section~S6 of the SI).\\

\Cref{eq:arh_operator} is presented as a subspace projection but may equally well be derived as a quasi-Newton update.
The update that makes the least change in Frobenius norm to a given initial approximation, $\mathcal{B}_0$, subject to the multisecant conditions of \Cref{eq:multisecant}, is
\begin{equation}\label{eq:good_broyden}
    \mathcal{B} = \mathcal{B}_0 + \left(\ket{\mathbf{Y}}-\mathcal{B}_0\ket{\mathbf{S}}\right)\mathbf{T}^{-1}\bra{\mathbf{S}} \ ,
\end{equation}
which, for $m=1$, reduces to Broyden's first method,\cite{Broyden1965} known in the multisecant literature as Type-I.\cite{Fang2009}
Setting $\mathcal{B}_0=\mathbf{0}$ reproduces \Cref{eq:arh_operator} identically, thus allowing for ARH to be identified as the multisecant Type-I Broyden approximation to the Fock response built from a zero initial approximation~\cite{Rohwedder2011}, while the static part of \Cref{eq:exact_hessian} is retained exactly rather than approximated.
DIIS, by contrast, is a so-called multisecant Type-II method, imposing least change on the inverse Jacobian instead~\cite{Eyert1996, Fang2009, Rohwedder2011}.
The zero initial approximation is structural rather than a matter of convenience: a quasi-Newton implementation ordinarily takes $\mathcal{B}_0$ to be the identity scaled by a positive constant to supply background curvature along all directions not covered by the history, but here that background is already present exactly in the static term.
Approximating only the expensive part of a Hessian by secant updates, while keeping the inexpensive remainder exact, is known as a structured quasi-Newton method.\cite{Dennis1981, Dennis1989}
A positive definite $\mathcal{B}_0$ would thus only add artificial curvature to the response block, which could mask the negative curvature that the response carries away from a minimum.\\

As for the actual implementation of ARH, the projectors of \Cref{eq:exact_hessian} can be conveniently absorbed into the history by defining the projected, antisymmetric history matrices, $\ket{\mathbf{s}_i}\equiv\mathcal{C}(\mathbf{S}_i)$ and $\ket{\mathbf{y}_i}\equiv\mathcal{C}(\mathbf{Y}_i)$.
Using these, the response block of ARH becomes a pure low-rank operator in the compact parameter space, in which an antisymmetric matrix, $\mathbf{X}$, is represented by the vector, $\mathbf{X}^p$, of its independent elements (Sections~S3.4 and S5.1 of the SI),
\begin{equation}\label{eq:lowrank_form}
    \bm{\xi}^{[2]}_\text{resp} = 4n_s\,\ket{\mathbf{y}^{p}}\,\mathbf{T}^{-1}\,\bra{\mathbf{s}^{p}} \ .
\end{equation}
\Cref{eq:lowrank_form} can be evaluated as two dense matrix-vector products.
A pivoted, rank-revealing Cholesky factorization, $\mathbf{T}=\mathbf{R}^\dagger\mathbf{R}$, which simultaneously discards history entries that happen to be numerically dependent on earlier ones (Section~S5.2 of the SI), now effectively removes the metric by means of orthonormalization,
\begin{align}\label{eq:orthonormal_history}
    \ket{\tilde{\mathbf{S}}} &= \ket{\mathbf{S}}\mathbf{R}^{-1} \\
    \ket{\tilde{\mathbf{Y}}} &= \ket{\mathbf{Y}}\mathbf{R}^{-1} \ ,
\end{align}
and likewise for the projections, $\ket{\tilde{\mathbf{s}}}=\ket{\mathbf{s}}\mathbf{R}^{-1}$ and $\ket{\tilde{\mathbf{y}}}=\ket{\mathbf{y}}\mathbf{R}^{-1}$, so that $\mathbf{T}^{-1}$ drops out of \Cref{eq:arh_operator,eq:lowrank_form} and the curvature matrix becomes $\tilde{\mathbf{A}}=\braket{\tilde{\mathbf{S}}|\tilde{\mathbf{Y}}}=\mathbf{R}^{-\dagger}\mathbf{A}\mathbf{R}^{-1}$.\\

All approximations to follow in \Cref{sec:hierarchy} take the same general form, $\ket{\mathbf{X}}\mathbf{M}\bra{\mathbf{Z}}$, with outer directions taken from $\ket{\tilde{\mathbf{S}}}$ and $\ket{\tilde{\mathbf{Y}}}$ and a coupling matrix, $\mathbf{M}$, built from inner products of the unprojected history, which is the compact representation in which limited-memory quasi-Newton matrices are conventionally stored and applied.\cite{Byrd1994}
Since $\mathcal{C}$ acts only on the outer directions, the corresponding contribution to the Hessian follows, as in \Cref{eq:lowrank_form}, by replacing $\ket{\tilde{\mathbf{S}}}\rightarrow\ket{\tilde{\mathbf{s}}}$ and $\ket{\tilde{\mathbf{Y}}}\rightarrow\ket{\tilde{\mathbf{y}}}$ with $\mathbf{M}$ unchanged. This implies that each of the updates of the present work will be fully specified by its direction sets and coupling matrix alone.

\subsubsection{Hierarchy of Symmetric Updates}\label{sec:hierarchy}

We now construct symmetric replacements for ARH, which in the orthonormalized basis reads $\mathcal{B}_\text{ARH}=\ket{\tilde{\mathbf{Y}}}\bra{\tilde{\mathbf{S}}}$ (cf. \Cref{eq:arh_operator}). The same split by spin channel, as we have opted for in the case of ARH ({\textit{vide supra}}), is repeated for all of the updates to follow.\\

The most na{\"i}ve symmetrization simply averages $\mathcal{B}_\text{ARH}$ with its adjoint version, i.e.,
\begin{equation}\label{eq:b_symm_arh}
    \mathcal{B}_\text{sym} = \tfrac12\left(\ket{\tilde{\mathbf{Y}}}\bra{\tilde{\mathbf{S}}} + \ket{\tilde{\mathbf{S}}}\bra{\tilde{\mathbf{Y}}}\right) \ ,
\end{equation}
and the multisecant conditions will no longer be satisfied exactly but---given how $\tilde{\mathbf{A}}$ is symmetric (\Cref{eq:a_symmetric})---still hold in the projection onto $\mathrm{span}\{\mathbf{S}\}$.
The least-change symmetric operator that instead satisfies {\textit{all}} multisecant conditions in an exact manner, i.e., the symmetry-constrained counterpart of \Cref{eq:good_broyden}, but once again with a zero initial approximation, $\mathcal{B}_0=\mathbf{0}$, is the multisecant generalization of the so-called Powell symmetric Broyden (PSB) update (cf. Section~S7 of the SI)~\cite{Powell1970, Schnabel1983},
\begin{equation}\label{eq:b_ms_psb}
    \mathcal{B}_\text{MS-PSB} = \ket{\tilde{\mathbf{Y}}}\bra{\tilde{\mathbf{S}}} + \ket{\tilde{\mathbf{S}}}\bra{\tilde{\mathbf{Y}}} - \ket{\tilde{\mathbf{S}}}\tilde{\mathbf{A}}\bra{\tilde{\mathbf{S}}} \ .
\end{equation}
Splitting the response into its projection onto the history and the remainder orthogonal to it, $\ket{\tilde{\mathbf{Y}}}=\ket{\tilde{\mathbf{S}}}\tilde{\mathbf{A}}+\ket{\tilde{\mathbf{Y}}_\perp}$, both updates can be seen to take the same common form
\begin{equation}\label{eq:b_split_perp}
    \mathcal{B} = \ket{\tilde{\mathbf{S}}}\tilde{\mathbf{A}}\bra{\tilde{\mathbf{S}}} + \gamma\left(\ket{\tilde{\mathbf{Y}}_\perp}\bra{\tilde{\mathbf{S}}}+\ket{\tilde{\mathbf{S}}}\bra{\tilde{\mathbf{Y}}_\perp}\right) \ ,
\end{equation}
with $\gamma=\frac12$ for $\mathcal{B}_\text{sym}$ and $\gamma=1$ for $\mathcal{B}_\text{MS-PSB}$.
Both thus retain the sampled curvature exactly while, simultaneously, coupling the history to the response outside of it, which raises their rank to up to $2m$, although the na{\"i}ve symmetrization in \Cref{eq:b_symm_arh} halves this coupling.
Since $\braket{\tilde{\mathbf{Y}}_\perp|\tilde{\mathbf{S}}}=\mathbf{0}$, $\mathcal{B}\ket{\tilde{\mathbf{S}}}=\ket{\tilde{\mathbf{S}}}\tilde{\mathbf{A}}+\gamma\ket{\tilde{\mathbf{Y}}_\perp}$, which recovers $\ket{\tilde{\mathbf{Y}}}$ only for $\gamma=1$ (\Cref{eq:b_ms_psb}).\\

The coupling in \Cref{eq:b_split_perp} comes at a price, though: even when $\mathcal{G}$ (and $\tilde{\mathbf{A}}$ with it) is positive definite, the two rank-$2m$ updates carry one direction of negative curvature for each independent direction, up to $m$, for which the response history leaves $\mathrm{span}\{\mathbf{S}\}$ (Section~S7 of the SI).
Near a minimum, the positive definite static part typically outweighs these spurious negative eigenvalues, but they still lower the model curvature along the directions that have never been sampled and thereby risk distorting the trust region step, whose level shift cannot exceed the lowest eigenvalue of the approximate Hessian (\Cref{sec:trust_region_solver}).
Two remedies exist, both of which restore the inertia of $\tilde{\mathbf{A}}$ and the rank, $m$.
MS-SP removes the coupling entirely by restricting $\mathcal{B}$ to $\mathrm{span}\{\mathbf{S}\}$, in which case only the sampled curvature remains,
\begin{equation}\label{eq:b_ms_sp}
    \mathcal{B}_\text{MS-SP} = \ket{\tilde{\mathbf{S}}}\tilde{\mathbf{A}}\bra{\tilde{\mathbf{S}}} \ ,
\end{equation}
at the price of discarding $\ket{\tilde{\mathbf{Y}}_\perp}$, i.e., all information on the response outside the history subspace, and with it the exact satisfaction of the multisecant conditions.
MS-SR1 instead keeps $\ket{\tilde{\mathbf{Y}}_\perp}$ by building $\mathcal{B}$ on $\mathrm{span}\{\mathbf{Y}\}$, $\mathcal{B}=\ket{\tilde{\mathbf{Y}}}\mathbf{M}\bra{\tilde{\mathbf{Y}}}$, where imposing the multisecant conditions exactly, $\mathcal{B}\ket{\tilde{\mathbf{S}}}=\ket{\tilde{\mathbf{Y}}}\mathbf{M}\tilde{\mathbf{A}}=\ket{\tilde{\mathbf{Y}}}$, uniquely fixes the coupling matrix to $\mathbf{M}=\tilde{\mathbf{A}}^{-1}$,
\begin{equation}\label{eq:b_ms_sr1}
    \mathcal{B}_\text{MS-SR1} = \ket{\tilde{\mathbf{Y}}}\tilde{\mathbf{A}}^{-1}\bra{\tilde{\mathbf{Y}}} \ .
\end{equation}
For a history consisting of just a single density matrix ($m=1$), \Cref{eq:b_ms_sr1} reduces to the classical SR1 update from a zero initial approximation,\cite{Davidon1991, Broyden1967, Murtagh1970} and, in general, it can be conveniently identified as the multiple secant SR1 update from $\mathcal{B}_0=\mathbf{0}$~\cite{Schnabel1983}.
For a linear response, this coincides with the compact representation of $m$ consecutive classical SR1 updates.\cite{Byrd1994}
MS-SR1 is thus the unique member of the hierarchy of symmetric updates that is both exactly multisecant {\textit{and}} of rank $m$.
The compromise is the explicit need to calculate the inverse of $\tilde{\mathbf{A}}$, which no other update requires and whose construction is discussed in \Cref{sec:ms_sr1_inverse}.\\

\begin{table}[ht!]
    \centering
    \resizebox{\textwidth}{!}{
        \begin{tabular}{l c c c c c}
            \toprule
            Update & Symmetric & Multisecant conditions & Rank & $(\mathbf{S}/\mathbf{S}^\perp)$ blocks & Input $\rightarrow$ Response \\
            \midrule
            \textbf{ARH} & Never$^\text{a}$ & $\mathcal{B}\ket{\mathbf{S}}=\ket{\mathbf{Y}}$ always & $\leq m$ & $\begin{pmatrix} \bullet & 0\\ \bullet & 0\end{pmatrix}$ & ($\mathbf{S} \rightarrow \mathbf{Y}$) \\
            \textbf{Sym. ARH} & Always & $\mathcal{P}_{\mathbf{S}}(\mathcal{B}\ket{\mathbf{S}}-\ket{\mathbf{Y}})=0$ if $\tilde{\mathbf{A}}=\tilde{\mathbf{A}}^\dagger$ & $\leq 2m$ & $\begin{pmatrix}\bullet & \bullet \\ \bullet & 0\end{pmatrix}$ & ($\mathbf{S}{+}\mathbf{Y} \rightarrow \mathbf{S}{+}\mathbf{Y}$) \\
            \textbf{MS-PSB} & If $\tilde{\mathbf{A}}=\tilde{\mathbf{A}}^\dagger$ & $\mathcal{B}\ket{\mathbf{S}}=\ket{\mathbf{Y}}$ if $\tilde{\mathbf{A}}=\tilde{\mathbf{A}}^\dagger$ & $\leq 2m$ & $\begin{pmatrix}\bullet & \bullet\\ \bullet & 0\end{pmatrix}$ & ($\mathbf{S}{+}\mathbf{Y} \rightarrow \mathbf{S}{+}\mathbf{Y}$) \\
            \textbf{MS-SP} & If $\tilde{\mathbf{A}}=\tilde{\mathbf{A}}^\dagger$ & $\mathcal{P}_{\mathbf{S}}(\mathcal{B}\ket{\mathbf{S}}-\ket{\mathbf{Y}})=0$ always & $\leq m$ & $\begin{pmatrix}\bullet & 0 \\ 0 & 0\end{pmatrix}$ & ($\mathbf{S} \rightarrow \mathbf{S}$) \\
            \textbf{MS-SR1} & If $\tilde{\mathbf{A}}=\tilde{\mathbf{A}}^\dagger$ & $\mathcal{B}\ket{\mathbf{S}}=\ket{\mathbf{Y}}$ if $\tilde{\mathbf{A}}=\tilde{\mathbf{A}}^\dagger$ & $\leq m^\text{b}$ & $\begin{pmatrix}\bullet & \bullet\\ \bullet & \bullet\end{pmatrix}$ & ($\mathbf{Y} \rightarrow \mathbf{Y}$) \\
            \bottomrule
        \end{tabular}
    }
    \caption{Comparison of multisecant Hessian approximations. Blocks refer to the partitioning of the operator with respect to $\mathrm{span}\{\mathbf{S}\}$ and its orthogonal complement, and $\mathcal{P}_{\mathbf{S}}=\ket{\tilde{\mathbf{S}}}\bra{\tilde{\mathbf{S}}}$ is the orthogonal projector onto the former of these two. $^\text{a}$ARH is symmetric only if both $\tilde{\mathbf{A}}=\tilde{\mathbf{A}}^\dagger$ and $\mathrm{span}\{\mathbf{Y}\}\subseteq\mathrm{span}\{\mathbf{S}\}$; the latter never holds for a genuine response history. $^\text{b}$In practice, MS-SR1 is fitted separately to the Coulomb and exchange responses (cf. the discussion in \Cref{sec:ms_sr1_inverse}), which raises the rank of the linear block to at most $2m$; any negative curvature introduced by this will, however, never exceed that of exact exchange.}
    \label{tab:multisecant_methods}
\end{table}
The different updates introduced in \Cref{sec:arh,sec:hierarchy} are summarized and conceptually compared in \Cref{tab:multisecant_methods}.
Mathematically, they differ in three properties that are bound to influence the quality of the trust region model: symmetry, exact satisfaction of the multisecant conditions, and use of the full response history while preserving the inertia of the sampled curvature.
ARH gives up symmetry, while symmetrized ARH and MS-PSB both restore it at the price of rank $2m$ and spurious negative curvature.
Moreover, symmetrized ARH satisfies the multisecant conditions only in projection. Next, MS-SP restores the inertia only by discarding the response outside $\mathrm{span}\{\mathbf{S}\}$, while MS-SR1 alone combines all three properties, provided the inverse of $\tilde{\mathbf{A}}$ is stabilized (\Cref{sec:ms_sr1_inverse}).
On these grounds, one may expect ({\textit{i}}) MS-SR1 to be the most efficient of the updates, ({\textit{ii}}) the two rank-$2m$ updates to deteriorate as a long history accumulates directions outside $\mathrm{span}\{\mathbf{S}\}$, and ({\textit{iii}}) MS-SP to be limited by the information it discards.
These expectations, based on theoretical arguments, are numerically tested in \Cref{sec:efficiency}.
In terms of computational cost, the updates are, by contrast, practically indistinguishable: all are assembled from the same secant pairs, i.e., from Fock matrices computed during the optimization, so none requires additional J/K builds, and they differ only in dense linear algebra on the history, whose cost grows only linearly with the number of parameters and is thus negligible compared to that of a J/K build.

\subsubsection{Extensions to KS-DFT}\label{sec:nonlinear}

For KS-DFT, the Fock matrix additionally contains the $xc$ potential, which is not linear in $\mathbf{D}$.
\Cref{eq:exact_secant,eq:a_symmetric} then hold only for the linear part of the response, i.e., that of $\mathcal{G}$, which for hybrid functionals includes the exact exchange.
Every member of the hierarchy in \Cref{tab:multisecant_methods} is therefore assembled from a linear and a non-linear block that share the density history, $\mathbf{S}_i$, but split its response into $\mathbf{Y}_{\text{lin},i}=\mathcal{G}(\mathbf{S}_i)$ and the remaining change of the $xc$ potential, $\mathbf{Y}_{\text{nl},i}=\mathbf{Y}_i-\mathbf{Y}_{\text{lin},i}$, the latter only used for pairs close to the current point (cf. Section~S8.2 of the SI). Furthermore, whenever the curvature matrix enters an update explicitly, this is replaced in each block by its symmetric part only.
Finally, in the unrestricted case, the non-linear block of MS-SR1 is the only one not split by spin channel, since its Ansatz requires every history column to be a genuine secant pair, whereas the $xc$ response is only known for a simultaneous change of both spin densities (see Section~S8 of the SI for details).

\subsubsection{Inverting the Curvature Matrix in MS-SR1}\label{sec:ms_sr1_inverse}

Since MS-SR1 inverts the curvature matrix, a history direction that is nearly orthogonal to its own response would inject an arbitrarily large curvature into the model, as for the classical SR1 update.\cite{Nocedal2006}
In the linear block, this is avoided by applying \Cref{eq:b_ms_sr1} separately to the Coulomb and exchange parts of the response history, $\ket{\mathbf{Y}_\text{lin}}=\ket{\mathbf{Y}_\text{J}}-\ket{\mathbf{Y}_\text{K}}$, thus yielding two updates, $\mathcal{B}_\text{J}$ and $\mathcal{B}_\text{K}$, respectively.
Since each kernel is positive semidefinite, each update becomes a so-called Nystr{\"o}m approximation of its kernel, known in electronic-structure theory also as a L\"owdin inner projection and bounded by the kernel itself~\cite{Loewdin1965, Loewdin1971}.
The difference, $\mathcal{B}_\text{J}-\mathcal{B}_\text{K}$, has rank up to $2m$ and may carry negative curvature, which, however, never exceeds that of exact exchange (Section~S9 of the SI).
In the non-linear block, the curvature matrix is instead decomposed into its eigenvectors, and each resulting term of rank 1 is discarded if its combined history direction is nearly orthogonal to its own response. This is the SR1 skipping test,\cite{Conn1991, Nocedal2006} applied to each of the terms (Section~S9 of the SI).
Altogether, MS-SR1 reads
\begin{equation}\label{eq:b_ms_sr1_dft}
    \mathcal{B}_\text{MS-SR1}
      = \mathcal{B}_\text{J} - \mathcal{B}_\text{K}
      + \ket{\tilde{\mathbf{Y}}_\text{nl}}\tilde{\mathbf{A}}_\text{nl}^{-1}
        \bra{\tilde{\mathbf{Y}}_\text{nl}} \ ,
\end{equation}
where $\tilde{\mathbf{Y}}_\text{nl}$ and $\tilde{\mathbf{A}}_\text{nl}$ are the orthonormalized non-linear response history and its symmetrized curvature matrix, respectively. For HF, only the difference, $\mathcal{B}_\text{J}-\mathcal{B}_\text{K}$, remains.\\

Despite the similar names, MS-SR1 should not be confused with the MSR1 method of the density-mixing literature,\cite{Marks2013, Marks2021} which updates an inverse Jacobian rather than approximating the curvature by a symmetric operator.
Its relation, and that of the other updates of \Cref{tab:multisecant_methods}, to the multisecant methods of the density-mixing kind is discussed in Section~S10 of the SI.

\subsection{Implementation}\label{sec:implementation}

\subsubsection{Inverse of the Approximate Hessian}\label{sec:hessian_inverse}

Every approximate Hessian considered here consists of the exact static part (Equation~(S14) of the SI) and a response contribution of low rank, \Cref{eq:lowrank_form}.
The static part is diagonal in the basis of the eigenvectors of the $oo$ and $vv$ blocks of the Fock matrix (i.e., differences of orbital energies).
This implies that the inverse of the approximate Hessian shifted by an arbitrary scalar, $(\bm{\xi}^{[2]}-\mu\mathbf{1})^{-1}$, follows exactly from the Sherman--Morrison--Woodbury matrix identity~\cite{Hager1989}, at the cost of a linear system whose dimension is the rank of the response contribution (Section~S11.1 of the SI).
Since computing the inverse thus requires no J/K builds, it is available at negligible cost, and we will here use it to serve as the preconditioner of both the trust region solver (\Cref{sec:trust_region_solver}) and the stability analysis (\Cref{sec:stability}).

\subsubsection{Trust Region Subproblem Solver}\label{sec:trust_region_solver}

As is clear from \Cref{tab:multisecant_methods}, every approximate Hessian discussed herein bar ARH is symmetric.
Comparing the different updates on as equal a footing as possible thus places demands on the underlying solver for the trust region subproblem to ensure that this remains well defined even for an asymmetric Hessian. This requirement, however, rules out the conventional augmented Hessian approach,\cite{Lengsfield1980, Jensen1984, Salek2007, Hoeyvik2012a, HelmichParis2021} given how the justification of its step rests intimately on intrinsic symmetry properties of the Hessian (cf. Section~S11.4 of the SI).\\

As an alternative procedure, every single macroiteration of our solver implementation in \otr{} instead determines the step, $\bm{\kappa}$, from the trust region subproblem itself,
\begin{equation}
    \min_{\|\bm{\kappa}\|\leq h} \ \bm{\xi}^{[1]\dagger}\bm{\kappa} + \frac{1}{2}\bm{\kappa}^\dagger\bm{\xi}^{[2]}\bm{\kappa} \ ,
    \label{eq:trust_region_subproblem}
\end{equation}
where $h$ is the trust radius and $\bm{\xi}^{[2]}$ denotes whichever Hessian defines the quadratic model.
The global solution to \Cref{eq:trust_region_subproblem} satisfies the level-shifted Newton equations,
\begin{equation}
    \left(\bm{\xi}^{[2]}-\mu\mathbf{1}\right)\bm{\kappa} = -\bm{\xi}^{[1]} \ ,
    \label{eq:level_shifted_newton}
\end{equation}
with a level shift, $\mu\leq\min(0,\epsilon_1)$, that vanishes unless the step lies on the trust region boundary.
Here, $\epsilon_1$ is the lowest eigenvalue of the Hessian.\cite{Sorensen1982, More1983}
For a given $\mu$, \Cref{eq:level_shifted_newton} is solved in a reduced space by an LU factorization~\cite{Davidson1975}, requiring neither symmetry nor positive definiteness of the reduced-space Hessian, and $\mu$ is determined by bisection such that $\|\bm{\kappa}(\mu)\|=h$.\\

The so-called hard case of the trust region subproblem,\cite{Sorensen1982, More1983, Conn2000, Nocedal2006} in which ({\textit{i}}) the gradient has no component along the eigenvector of a negative lowest Hessian eigenvalue and ({\textit{ii}}) the level-shifted Newton step in the remaining eigenvectors fails to reach the trust region boundary, is not merely a theoretical peculiarity, particularly so for the history-based Hessians of the present work.
Outside the history, the approximation reduces to its static part, whose lowest eigenvectors are individual orbital rotations with a single Fock matrix element as their gradient component, and these will frequently vanish on account of symmetry (Section~S11.3 of the SI).
We now treat this scenario explicitly. A step that remains within the trust region for a level shift just below the lowest eigenvalue is completed along the corresponding eigenvector up to the boundary (Section~S11.5 of the SI).
In the case of the updates of \Cref{tab:multisecant_methods}, the residuals become preconditioned with the exact level-shifted inverse of the approximate Hessian (\Cref{sec:hessian_inverse}).
If a step is rejected, the reduced space is retained and the subproblem is solved again for the reduced trust radius, rebuilding the Hessian whose history now includes the rejected point (\Cref{sec:secant_pairs}).
All further details are provided in Section~S11 of the SI.

\subsubsection{Tight Convergence to Minima}\label{sec:precision}

Since the energy is variational, its error decreases quadratically with the remaining orbital gradient, whereas any quantity that is not, such as the density and the properties derived from it or the orbitals that enter subsequent response and correlated calculations, retains an error that is linear in it.
For an approximate Hessian, however, tight convergence matters for a second reason concerned with the ability to escape saddle points.
The reason is the following: the SCF history carries no curvature along directions never sampled, but these directions are far from random: on a quadratic surface, successive gradients will span a Krylov subspace of the Hessian, in which its extremal eigenvalues---the lowest among them---are resolved first~\cite{Lanczos1950, Kuczynski1992}.
Moreover, near a saddle point, any component along a direction of negative curvature is amplified rather than damped from one iteration to the next, such that plain gradient descent can only converge onto a saddle point from starting points with no component whatsoever along such a direction~\cite{Lee2016}.
This guarantee is only asymptotic, however, since a finite convergence threshold may still be met close to a saddle point before the amplified component has grown, the more so the shallower the negative curvature.
The longer the optimization proceeds, the more this component grows and the more directions the history samples.
Since every update of \Cref{tab:multisecant_methods} retains the sampled curvature exactly (\Cref{sec:hierarchy}), a direction of negative curvature enters the model with its exact curvature as soon as the history spans it, such that a saddle point can, in principle at least, be left without the need for any subsequent stability analysis. \Cref{sec:reliability} will numerically test this theoretical expectation.
However, turning tight convergence into a robust route to a minimum requires two ingredients: an optimization that remains well defined beyond the point at which the energy can be resolved, and steps that sample more directions than the gradient alone would visit.\\

First, given that the acceptance of a step and update of the trust radius are conventionally decided on the basis of a ratio of actual to predicted change in energy, this will risk being drowned in rounding noise of order $\mathcal{O}(\epsilon|E|)$ ($\epsilon$ being the machine precision and $E$ the total energy) long before the gradient does.
A step whose actual and predicted energy changes both fall below this resolution is therefore taken and judged by the gradient at the new point instead, and the trust radius is updated with the energy change estimated from the gradients at both ends of the step.
Maximum precision is declared once a retried step becomes no longer than $\sqrt{\epsilon}$, or once gradient changes are themselves dominated by rounding noise (Section~S11.7 of the SI).\\

Second, the subproblem is solved for a gradient perturbed by a small random vector---akin to perturbed gradient descent~\cite{Jin2017}---whose norm, relative to that of the gradient, equals the residual tolerance of the preceding subproblem.
Every step, and with it the history, thereby retains a component along directions that the gradient alone would never visit. As the optimization proceeds, the approximate Hessian thus samples an increasing number of directions, making it considerably more likely to detect negative curvatures and leave a saddle point on its own account.
Since the perturbation lies within the accuracy to which the microiterations solve for the step anyway, and it automatically shrinks with the gradient, it will never come to limit the attainable convergence of our implementation.
As a side effect, this same strategy also allows an optimization to depart from any potential point-group symmetry of its starting point, which random trial vectors in the reduced space alone cannot achieve for a Hessian that is built from a history that never leaves this symmetry subspace.

\subsubsection{Stability Analysis}\label{sec:stability}

Once convergence has been met in an SCF optimization using \otr{}, the character of the stationary point in question may optionally be determined (or checked) by an internal stability analysis,\cite{Seeger1977, Bauernschmitt1996} i.e., by determining the lowest eigenpair of the exact electronic Hessian of \Cref{eq:exact_hessian} using our implementation of the Davidson algorithm~\cite{Davidson1975}.
Importantly, our implementation allows for preconditioning of residuals not by the inverse Hessian diagonal but by the inverse of \Cref{sec:hessian_inverse}, level-shifted to the instability threshold (cf. \Cref{sec:comp_details} and Section~S11.8 of the SI).
The preconditioner thus contains the sampled response curvature along all history directions, whereas the exact Hessian linear transformation supplies the corresponding curvature along the unsampled directions.
If an instability is indeed found, the optimization resumes with a saddle escape, i.e., a step along the lowest eigenvector, scaled such that the gradient of the linearized model rises to one order of magnitude above its convergence threshold. Irrespective of how shallow a saddle point might be, this leaves the resumed optimization with a clear downhill gradient to follow towards the stable minimum.

\section{Computational Details}\label{sec:comp_details}

All calculations of the present work have been performed with an interface between \otr{} and {\texttt{PySCF}}\cite{Sun2018, Sun2020, Sun2026}, with $xc$ functionals from {\texttt{Libxc}}.\cite{Lehtola2018a}\bibnote{{\texttt{PySCF}} at commit {\texttt{602f8b3}} with {\texttt{Libxc}}~7.1.2, \otr{} at commit {\texttt{09676d9}}, its interface to {\texttt{PySCF}} at commit {\texttt{552c58a}}, and our reproduction of the original ARH method at commit {\texttt{ea50a9b}}.}
Each calculation was initiated from a default trial guess, constructed from a superposition of atomic densities (SAD)~\cite{Almloef1982, VanLenthe2006, Lehtola2019}.
The KS-DFT calculations employed the unpruned integration grid of level 4 in {\texttt{PySCF}}~\cite{Becke1988a,Treutler1995,Lebedev1999}, since our use of relatively tight convergence thresholds for the SCF necessitates finer grids than the default settings offer.
Convergence is measured by the root-mean-square (RMS) gradient, taken with respect to the number of parameters in the OAO basis for the MO and OAO bases to ensure that calculations in both are converged to the same limit.\\

Converged solutions are identified as saddle points only if the lowest eigenvalue of the exact Hessian lies below $-10^{-3}$~\Eh{}, since numerically small negative eigenvalues are frequently caused by noise from the integration grid rather than by a genuine instability.
DIIS is used to denote the commutator form in {\texttt{PySCF}} with its default subspace of 8 Fock matrices\cite{Pulay1980, Pulay1982}.
Instead of an energy criterion, these DIIS calculations are stopped by a check on the orbital gradient alone, at the same RMS gradient tolerance per OAO parameter as is used in the \otr{} runs.
Throughout, the computational cost is measured by the number of Coulomb and exchange (J/K) builds, the dominant factor for all methods considered herein.

\subsection{Benchmark}\label{sec:comp_benchmark}

\Cref{sec:efficiency,sec:reliability} present results for the same benchmark set as used in \citeref{Greiner2026}, comprising a limited number of pathological systems: \ce{Ni2}, \ce{NiC}, \ce{Cr2}, \ce{CrC}, \ce{Ti2O4}, \ce{UF4}, and \ce{UO2(OH)4}. All the calculations have been run using the exact same geometries, basis sets, and labeled electronic states.
For each system, a singlet state with a restricted and a triplet state with an unrestricted reference have been computed at the HF level and with the PBE,\cite{Perdew1996, Perdew1997} B3LYP,\cite{Becke1988, Lee1988, Vosko1980, Becke1993, Stephens1994} and $\omega$B97X\cite{Chai2008} functionals, giving 56 instances all in all.
Every calculation has been converged to within two thresholds on the RMS gradient, $10^{-5}$~\Eh{} and $10^{-7}$~\Eh{}.
To assess the dependence on the threshold, ARH and MS-SR1 have moreover been converged to $10^{-6}$~\Eh{} and $10^{-8}$~\Eh{}, and, for the case of HF, even down to $10^{-10}$~\Eh{} (Section~S13 of the SI).\\

We compare eight methods.
Within \otr{}, the hierarchy of \Cref{tab:multisecant_methods}---ARH, symmetrized ARH, MS-PSB, MS-SP, and MS-SR1---is compared with an exact Hessian baseline, all using the trust region solver of \Cref{sec:trust_region_solver}. Every method built around an approximate Hessian moreover includes the stability analysis of \Cref{sec:stability}, referred to in the following as a {\textit{stability check}}, together with the subsequent saddle escape whenever an instability is found, and both are counted in the total cost.
To separate the effect of the Hessian approximation from that of the actual implementation, the original ARH approximation of \citeref{Hoest2008} has further been reproduced.
Where the original publication admittedly leaves some details open for interpretation, our reference implementation adopts the choices of {\texttt{LSDalton}}:\cite{LSDalton} a history of the last 10 (HF) or 7 (KS-DFT) accepted steps, built from the full Fock matrix differences rather than split into a linear and a non-linear block (\Cref{sec:nonlinear}), an LU solution of the unfactorized metric rather than its pivoted Cholesky factorization (\Cref{sec:arh}), a single metric over both spins in the unrestricted case rather than one per spin channel, and the level-shifted diagonal preconditioner rather than the exact inverse of \Cref{sec:hessian_inverse}.
In the stability check, its Davidson iterations are preconditioned with the static part of the Hessian, level-shifted to an instability threshold of $-10^{-3}$~\Eh{} (cf. \Cref{sec:stability}). Finally, results are compared with DIIS, with neither damping nor level shifting enabled.
Each converged DIIS solution is subjected to the same stability check of \otr{} with the same instability threshold, but, in the absence of an approximate Hessian, with the Davidson iterations preconditioned with the Hessian diagonal of orbital energy differences, using the usual level shifting.
If an instability is indeed found, DIIS escapes the saddle point by rotating the orbitals along the unit-norm eigenvector, as in the stability analysis of {\texttt{PySCF}}, rather than by the scaled step of \Cref{sec:stability}, and is restarted from the resulting density with an empty subspace.
A DIIS calculation is counted as being unable to escape a saddle point once it returns to the same unstable solution.\\

Across all tested methods and applications of the present work, every converged solution is finally subjected to a {\textit{stability verification}}, i.e., a separate stability analysis using an exact Hessian and started from scratch, which, unlike the stability check, is not an (optional) intrinsic part of any method and is therefore not included in the total cost.
It only serves the purpose of verifying convergence.
All calculations have been limited to 5,000 iterations, i.e., macroiterations for the methods within \otr{} and total SCF cycles (incl. restarts) in the case of DIIS.
Computational cost will be decomposed into J/K builds required for density updates, energy evaluations at trial points, Hessian linear transformations in the optimization (only relevant when employing an exact Hessian), and those involved in any intermediate stability checks.
For DIIS, density updates include the build at the starting density of the initial run as well as every potential restart.
Results in an OAO basis are discussed in \Cref{sec:efficiency,sec:reliability} whereas corresponding results in the arguably more standard MO basis are provided in Section~S12 of the SI, alongside all converged energies relative to the lowest solution found for each instance in the respective basis (Section~S14 of the SI).

\subsection{Larger Systems}\label{sec:comp_large_systems}

To compare a few of the methods in more standard and routine settings, ARH and MS-SR1 are further applied together with DIIS in \Cref{sec:scalability} to four spatially larger molecules: valinomycin (\ce{C54H90N6O18}, 1542 basis functions), cyanocobalamin (vitamin \ce{B12}, \ce{C63H88CoN14O14P}, 1763 basis functions), Kitajima's dicopper model of hemocyanin\cite{Kitajima1992} (1502 basis functions), and the quintuply bonded \ArCrCrAr{} system~\cite{Nguyen2005} (\ce{C60H74Cr2}, 1272 basis functions).
Valinomycin serves here as a closed-shell organic control, whereas the hemocyanin model is a known challenge for DIIS.\cite{HelmichParis2021}
We compute singlet states of valinomycin and cyanocobalamin but both a singlet and a triplet solution for the hemocyanin model and \ArCrCrAr{}, with restricted and unrestricted references, respectively, all at the HF, PBE, B3LYP, and $\omega$B97X levels with the def2-SVP basis set.\cite{Weigend2005}
Coulomb and exchange, including the long-range exchange of $\omega$B97X, are density-fitted with the def2-universal-jkfit basis,\cite{Weigend2008} so that all methods use the same Hamiltonian and every Fock build costs the same.
All calculations have been limited to 300 iterations and converged to within an RMS gradient threshold of $10^{-7}$~\Eh{}, chosen so as to compare all methods on equal terms, since DIIS cannot be reliably converged much tighter.\\

As per more conventional practice, in the applications of \Cref{sec:scalability}, ARH and MS-SR1 operate in the MO rather than OAO basis, on par with DIIS, with all other settings kept otherwise as in the preceding benchmarks of \Cref{sec:comp_benchmark}.
In addition to plain DIIS, four common convergence aids have been applied, each with the documented defaults of a widely used program, expressed using the controls of {\texttt{PySCF}}: damping~\cite{Zerner1979}, as implemented in {\texttt{ORCA}}~\cite{Neese2025a}, in addition to level shifting~\cite{Saunders1973, Guest1974}, a combination with the ARH energy function of \citeref{Hoest2008} (ADIIS)~\cite{Hu2010}, and using pseudo-fractional occupation numbers (pFON)~\cite{Rabuck1999}, all three as implemented in {\texttt{Q-Chem}}~\cite{Epifanovsky2021}.
Further details on all of these are provided in Section~S15 of the SI.\\

In contrast to the benchmark calculations of \Cref{sec:efficiency,sec:reliability} (but motivated by results for these, {\textit{vide infra}}), the calculations of \Cref{sec:scalability} have all been run with intermediate stability checks disabled during the optimization.
Instead, a single stability verification within the spin restriction of the calculation classifies each converged solution as a minimum or a saddle point (once again not included in the cost).
The protocol thus reflects how SCF calculations are commonly run, in which a converged saddle point may be silently accepted.

\section{Results and Discussion}\label{sec:results}

\subsection{Efficiency}\label{sec:efficiency}

\begin{figure}[ht!]
    \centering
    \includegraphics[width=\textwidth]{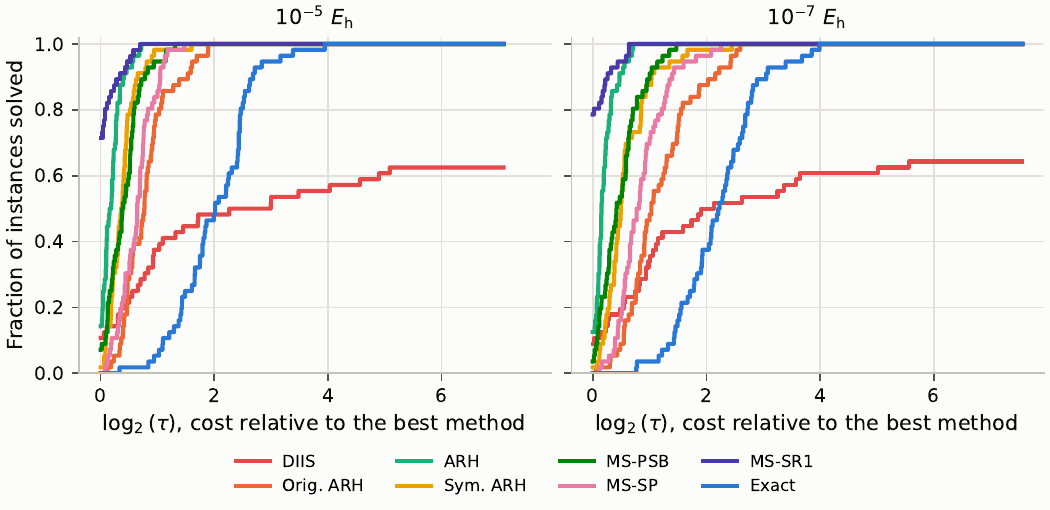}
    \caption{Performance profiles for both convergence thresholds in the OAO basis. An instance counts as solved once a method converges to a minimum. For details, please see the text.}
    \label{fig:performance_profile}
\end{figure}
\begin{figure}[ht!]
    \centering
    \includegraphics[width=\textwidth]{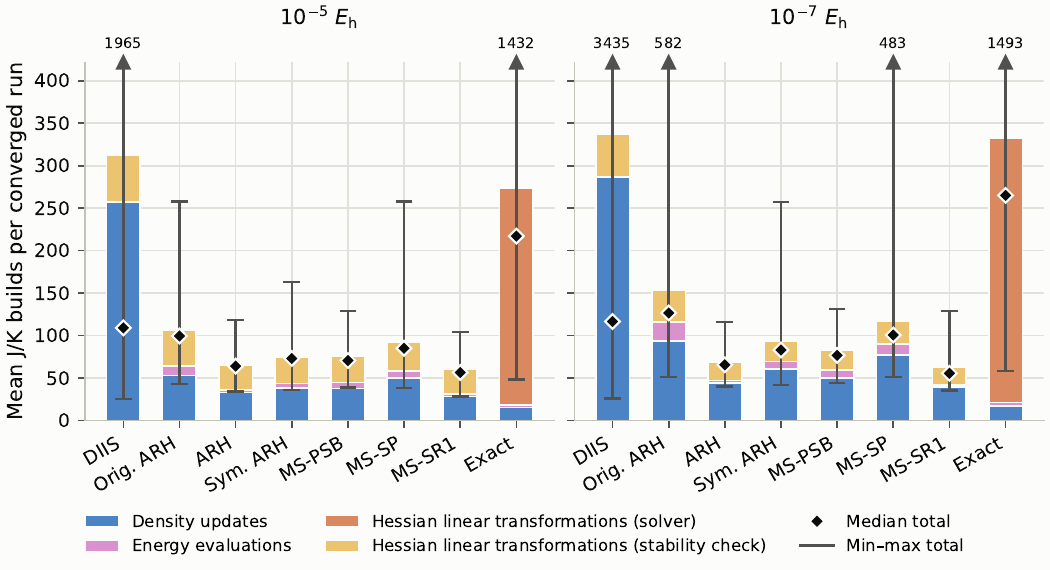}
    \caption{Cost decomposition (in terms of J/K builds) for both convergence thresholds in the OAO basis. Arrows mark maxima beyond the axis range, with their values given above.}
    \label{fig:cost_decomposition}
\end{figure}

We begin by presenting results for the 56 singlet and triplet instances of \Cref{sec:comp_benchmark}. \Cref{fig:performance_profile} compares the efficiency of the methods by means of so-called performance profiles\cite{Dolan2002}, in which a method that solves every single instance at the lowest cost would reach unity at $\log_2\tau=0$, with $\tau$ denoting the number of J/K builds relative to that of the cheapest method on the respective instance. The $y$-intercept thus gives the fraction of instances on which the method is the cheapest, the value of $\tau$ at which it reaches unity gives its largest cost relative to the cheapest method on any instance, and the level at which it saturates gives the fraction of instances it solves at all. Next, \Cref{fig:cost_decomposition} complements this analysis by decomposing the total cost of the converged calculations into the load (J/K builds) of their different components.\\

Comparing first ARH, as implemented here, to its original formulation, the results in \Cref{fig:performance_profile} show a substantial improvement, both on average and for the most difficult instances.
The performance profile of the present implementation is observed to always lie well above that of the original one, particularly so in the results obtained using the tighter convergence threshold, and it reaches unity at a much faster rate, solving every instance within about $1.7$ times the lowest cost, compared with about four to six times that for the original ARH.
In fact, the latter is observed to be the most expensive among those that implement an approximate Hessian.
From \Cref{fig:cost_decomposition}, the mean cost of the ARH implementation of the present work is lower by about 40\% at the looser and 55\% at the tighter of the two thresholds.
Since both implementations share the trust region solver of \Cref{sec:trust_region_solver} and the stability analysis of \Cref{sec:stability}, this difference stems from the construction of the Hessian approximation and the preconditioners that it permits, cf. the discussion of the original implementation in \Cref{sec:comp_benchmark}.\\

At the other end of the spectrum, MS-SR1 is the most efficient method overall by some margin.
From \Cref{fig:performance_profile}, it is observed to be the cheapest method on about three quarters of the instances at both thresholds, solving every instance within about $1.6$ times the lowest cost. From \Cref{fig:cost_decomposition}, its mean cost is about $7$--$9\%$ and its median cost about $12$--$18\%$ below that of the second best method, i.e., our implementation of ARH.
At the looser threshold, the most expensive MS-SR1 calculation is cheaper than that of any other method, whereas at the tighter threshold, its most expensive calculation requires about $10\%$ more J/K builds than the corresponding calculation using the ARH method: this calculation, on the triplet state of \ce{UF4} with $\omega$B97X, passes close to a shallow saddle point and leaves it along the negative curvature that its own model picks up, so that no saddle escape is needed, at the price of additional iterations.
The symmetric Hessian approximation of the MS-SR1 method of the present work hence not only comes without any general loss in efficiency but actually manages to improve upon the asymmetric one of ARH, which, as discussed previously, also lacks the theoretical guarantees of a symmetric trust region model.\\

Symmetry alone does not suffice, however.
The two rank-$2m$ updates, symmetrized ARH and MS-PSB, are both observed to be less efficient than ARH.
Their mean costs exceed that of MS-SR1 by about a quarter to a half, and their performance profiles in \Cref{fig:performance_profile} reach unity only at between about $2.5$ to $5$ times the lowest cost, with the largest gap observed for symmetrized ARH at the tighter convergence threshold.
This is a numerical manifestation of the spurious negative eigenvalues, discussed in  \Cref{sec:hierarchy}, which become relevant once a long history has accumulated directions outside $\mathrm{span}\{\mathbf{S}\}$, and which MS-SR1 avoids by construction.
Among the two symmetrized variants, MS-PSB, which satisfies the multisecant conditions exactly by design, is the least poor.
MS-SP, however, whose inertia is sound, on par with MS-SR1, happens to be the least efficient of all the symmetric updates of the present work, observing both the largest mean cost and spread, cf. \Cref{fig:cost_decomposition}. We attribute this to the fact that MS-SP discards the response outside the history subspace ($\ket{\tilde{\mathbf{Y}}_\perp}$ in \Cref{sec:hierarchy}), and thus does not make use of all the information that the SCF history provides.\\

Finally, the exact Hessian solves all instances at both thresholds (cf. \citeref{Greiner2026}), but at a cost that typically exceeds that of the most efficient method by a factor of $4$ to $5$, and even by up to about $17$x.
This cost is dominated by the Hessian linear transformations in the microiterations, although it requires the fewest density updates of all methods.
As is obvious from \Cref{fig:performance_profile}, DIIS, however, fails to converge to a stable minimum for about a third of all instances, requires at least as many J/K builds on average as second-order optimization for these systems using the exact Hessian, and exhibits by far the largest spread, cf. \Cref{fig:cost_decomposition}.

\subsection{Reliability}\label{sec:reliability}

\begin{figure}[ht]
    \centering
    \includegraphics[width=\textwidth]{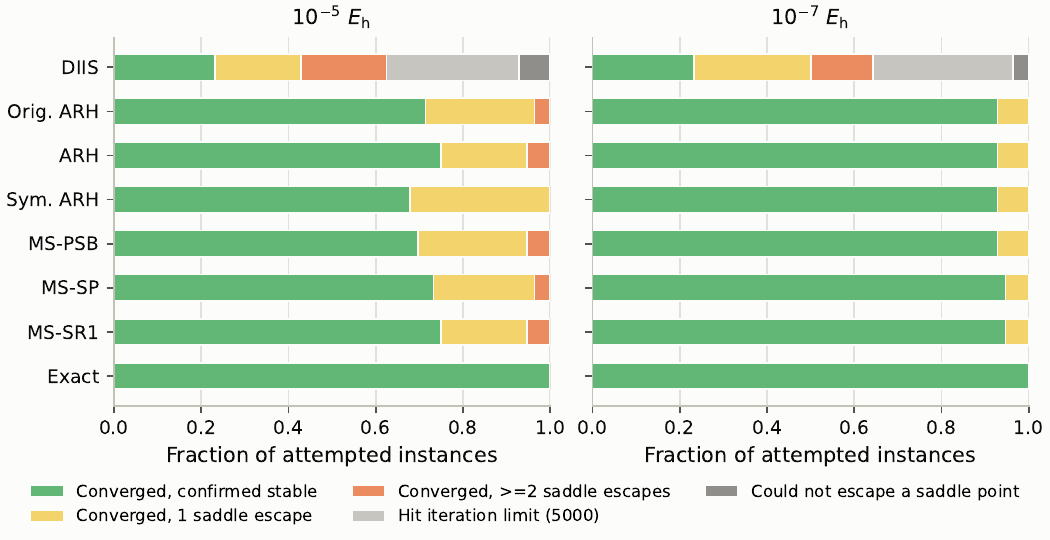}
    \caption{Summary of the calculations in \Crefrange{fig:performance_profile}{fig:cost_decomposition}.}
    \label{fig:reliability}
\end{figure}
\Cref{fig:reliability} summarizes the outcome of all of the calculations that make up \Crefrange{fig:performance_profile}{fig:cost_decomposition}.
Each of the methods that operate in terms of an approximate Hessian, including the original ARH implementation of \citeref{Hoest2008}, is found to converge to a stable minimum for every instance and at both convergence thresholds.
This robustness, however, is owed to the built-in stability checks: at the looser of the two thresholds ($10^{-5}$~\Eh{}), between a quarter and a third of all calculations initially converge onto a saddle point and reach a minimum only after one or more saddle escapes, cf.~\Cref{sec:stability}.
At the tighter threshold ($10^{-7}$~\Eh{}), this number drops to at most $4$ instances per method, each requiring no more than a single escape, and we will demonstrate shortly how one can avoid these altogether.\\

\begin{figure}[ht!]
    \centering
    \includegraphics[width=\textwidth]{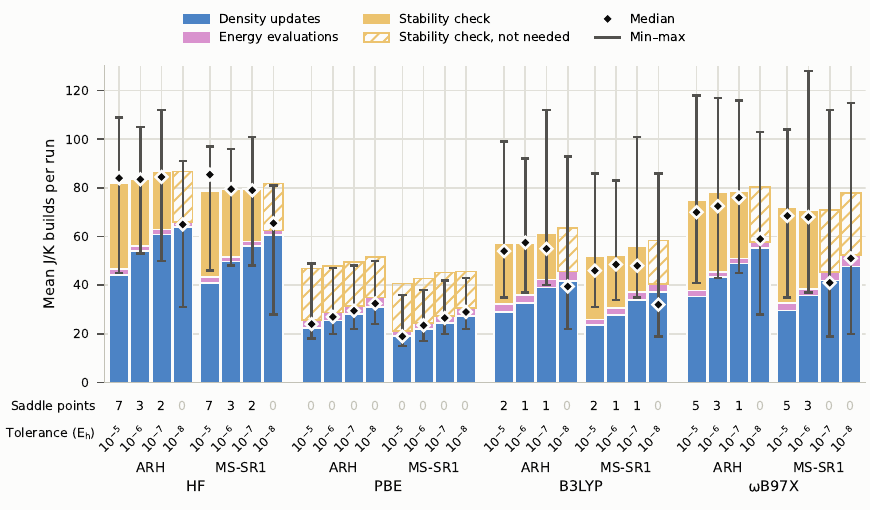}
    \caption{Cost and robustness of ARH and MS-SR1 in the OAO basis against the convergence threshold on the RMS gradient, for each mean-field method over its 14 instances. Numbers below the bars count the calculations that encountered a saddle point during the optimization. Where no single calculation converged onto an intermediate saddle point, the stability check was not needed; it is then drawn only as an outline and excluded from the statistics.}
    \label{fig:tolerance_oao}
\end{figure}

The results of \Cref{fig:reliability}, however, stand in contrast to the original work on ARH, which described the method as converging to a minimum by design, rendering a subsequent stability check unnecessary.\cite{Hoest2008a}
Although the pathological systems considered here are indeed all challenging---as evidenced, for instance, by the fact that the native second-order solvers of both {\texttt{PySCF}} and {\texttt{ORCA}} were previously found in \citeref{Greiner2026} to fail for several of these---the original ARH implementation converges to a saddle point as often as the other methods of the present work that use an approximate Hessian. As such, ARH would have silently converged to a false optimum in more than a quarter of the instances at the looser threshold, had it not been for the mechanism of \Cref{sec:stability}, and even in a few using the tighter threshold.
In line with this, the recent two-component relativistic extension of ARH in \citeref{Holzer2026} explicitly verifies every converged solution by a subsequent stability analysis, a step that a sufficiently tight convergence will nonetheless render redundant (cf. \Cref{fig:tolerance_oao}).\\

Common for all of the quasi-Newton methods studied here is the fact that the approximate Hessians are built exclusively from the visited directions.
The exact Hessian instead, whose model carries the curvature along all directions, converges directly to a stable minimum for every instance at both thresholds, as is guaranteed on the basis of theoretical arguments alone.
As argued in \Cref{sec:precision}, a longer optimization lets the history sample increasingly more directions, among them those of negative curvature, along which a saddle point can then be left during the optimization itself.
In fact, we have already seen this process manifest in the aforementioned $\omega$B97X calculation on the triplet state of \ce{UF4} (cf. \Cref{sec:efficiency}), where, at the tighter of the two thresholds, the extended history picked up the negative curvature of a nearby shallow saddle point and the optimization ultimately avoided it.
Equally important, this alternative strategy is also motivated by the statistical results across \Cref{fig:cost_decomposition}, which show how the cost of the added reliability gained through the stability checks amounts to about $35$--$50\%$ of the total cost of the quasi-Newton methods at the looser threshold.
Although this relative overhead decreases as the threshold is tightened---as ({\textit{i}}) fewer repeated checks are required and ({\textit{ii}}) the converged approximate Hessian contains the curvature along increasingly more sampled directions when preconditioning the Davidson iterations---it would nonetheless be preferable if the need for stability checks could be avoided in the first place.\\

The results in \Cref{fig:tolerance_oao} are testament to exactly this.
In all of these calculations, stability checks on the converged optima have been enforced---on par with the calculations behind \Cref{fig:performance_profile,fig:cost_decomposition,fig:reliability}---but what the results of the final stability verifications (done using an exact Hessian) show is that the need for such checks indeed goes away upon tightening the convergence threshold. Although the number of density updates obviously increases this way, the overall cost of the calculations---particularly when using MS-SR1---effectively drops, as can be seen by comparing the medians of the results for RMS gradient thresholds of $10^{-7}$~\Eh{} and $10^{-8}$~\Eh{} for any of the tested mean-field methods. Across all instances, the number of calculations that encounter a saddle point drops from 14 of 56 for both ARH and MS-SR1 at $10^{-5}$~\Eh{} to none at $10^{-8}$~\Eh{}, and without the now redundant stability check, the mean cost at the $10^{-8}$~\Eh{} threshold is lower than at $10^{-5}$~\Eh{} by 22\% for ARH and 24\% for MS-SR1.\\

PBE stands out in \Cref{fig:tolerance_oao} as the only level of theory for which neither ARH nor MS-SR1 encounters a single saddle point at any threshold.
More generally, we observe a trend of a decreasing number of calculations converging onto a saddle point when moving from HF over $\omega$B97X, with its full long-range exact exchange, and B3LYP to PBE.
This is in line with the observation that exact exchange drives symmetry breaking in SCF theory~\cite{Sherrill1999}, with increasing amounts adding spin-polarized minima and saddle points to an otherwise smoother energy landscape~\cite{Burton2021,Pillai2025}.
For the latter PBE functional, $\mathcal{G}$ reduces to the positive semidefinite Coulomb kernel only (cf. \Cref{sec:ms_sr1_inverse}), such that negative curvature may stem only from the static part, i.e., from a violation of the Aufbau principle, or from the non-linear $xc$ response.\\

It is important to emphasize how the use of RMS gradient thresholds down to $10^{-8}$~\Eh{} has strictly only been made possible due to the algorithmic optimizations discussed in \Cref{sec:precision}.
Although such a threshold ($10^{-8}$~\Eh{}) roughly corresponds to what can be reasonably resolved in the final energy to within standard floating point precision, applications within HF theory can actually be converged even tighter at a minimal extra cost (cf. Figure~S5 of the SI for similar results down to an RMS gradient threshold of $10^{-10}$~\Eh{}).
For applications within KS-DFT, however, the use of such very tight thresholds in turn requires a surplus of iterations with the integration grids used herein (cf. \Cref{sec:comp_details}), so that---irrespective of their benefits for accuracy---much finer grids, which reduce the numerical noise, are only warranted for the sake of convergence if this level of precision is actually sought.\\

We have made great efforts to lower the cost of running stability checks, to the extent even that running these, aided by a gradually improved preconditioning, can practically compensate for the additional iterations needed to tighten the convergence threshold from $10^{-5}$~\Eh{} to $10^{-7}$~\Eh{} and keep the overall cost nearly fixed.
However, as a stable minimum is always desired, converging the SCF iterations as tightly as numerically possible can actually, somewhat counterintuitively, lower the cost even further when using sophisticated Hessian approximations.
In stark contrast to the updates stands DIIS, for which tightening the convergence threshold does not offer any help whatsoever.
The calculations converge directly to a stable minimum for only $23\%$ of the instances at either threshold in \Cref{fig:reliability}, demanding saddle escapes for about $40\%$ of them, reaching the iteration limit for about $30\%$, and failing to escape a saddle point in a few cases, all at a significantly higher computational cost than the studied quasi-Newton methods.
On top of that, RMS gradient thresholds tighter than, say, $10^{-7}$~\Eh{} are more often than not numerically demanding, if not entirely out of scope.

\subsection{Scalability}\label{sec:scalability}

\begin{figure}[!htbp]
    \centering
    \includegraphics[width=\textwidth, trim=0 14 0 0.5, clip]{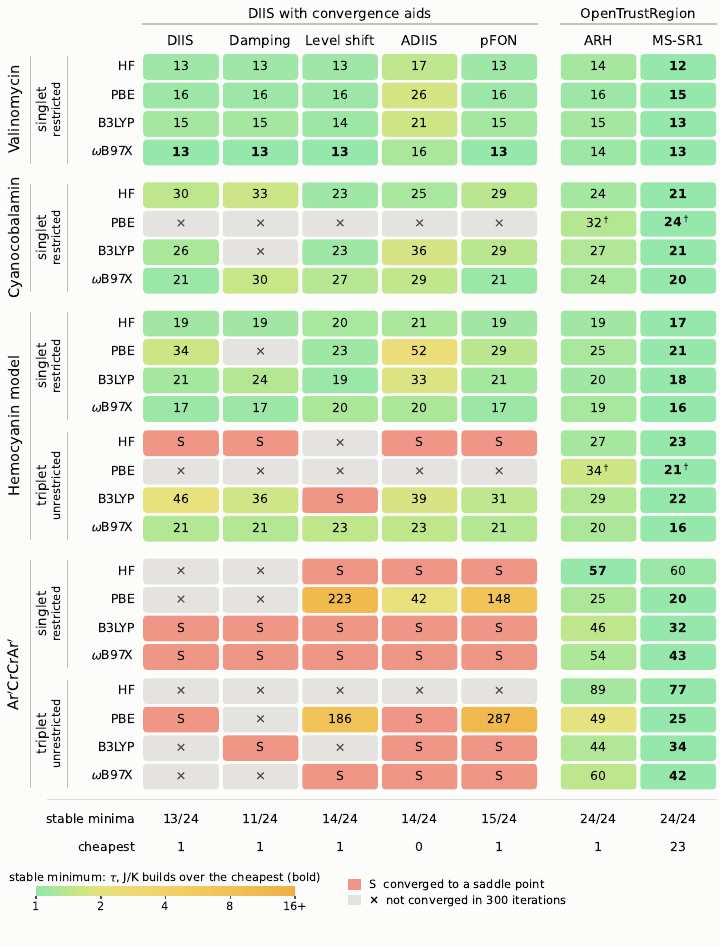} 
    \caption{Calculations on select larger systems. Numbers report the J/K builds, and a dagger marks a stable minimum that violates the Aufbau principle within a spin channel (see text).}
    \label{fig:heatmap}
\end{figure}
The results in \Cref{fig:heatmap} summarize the calculations on the larger systems of \Cref{sec:comp_large_systems} using an RMS gradient threshold of $10^{-7}$~\Eh{}.
Overall, ARH and MS-SR1 both reach a stable minimum on every instance, although, unlike in the calculations behind \Cref{fig:performance_profile,fig:cost_decomposition,fig:reliability,fig:tolerance_oao}, neither explicitly checks the stability during the optimization.
While a few of the pathological benchmark instances still converge onto a saddle point at this same threshold (\Cref{fig:tolerance_oao}), the present results thus suggest that $10^{-7}$~\Eh{} suffices for systems less demanding than those of the benchmark.
On each instance, all calculations that manage to converge onto a stable minimum find the exact same one.
MS-SR1 is the cheapest method on every instance except \ArCrCrAr{} in the singlet state with HF, where the optimized ARH implementation of the present work needs 3 J/K builds fewer.
Throughout, the MS-SR1 method needs between $12$ and $77$ J/K builds.
DIIS and its convergence aids, in contrast, reach a stable minimum on only $11$ to $15$ of the $24$ different instances.
Of their remaining $53$ calculations, $27$ do not converge within the set iteration limit and $26$ converge to saddle points, with lowest Hessian eigenvalues down to $-0.5$~\Eh{} and energies up to about $130$~kcal/mol above the minimum found by both ARH and MS-SR1.
While the former type of failure is trivially visible to an end user, in the absence of a stability analysis, each of the calculations suffering from the latter failure mode is silently indistinguishable from a regular converged SCF solution.\\

\ArCrCrAr{} is the most difficult system by some distance.
Plain DIIS reaches a minimum in none of the calculations, and the convergence aids only in two PBE instances, at between $2$ and $11$ times the J/K builds required by MS-SR1.
In all other instances, no DIIS-based method succeeds in reaching a stable minimum, whereas ARH and MS-SR1 converge within $32$ to $89$ J/K builds.
On the singlet instances of the other three systems, in contrast, the DIIS-based methods are mostly successful.
Apart from cyanocobalamin at the KS-DFT/PBE level, {\textit{vide infra}}, only two of their calculations, both with damping, do not converge, and all others reach a stable minimum at up to about $2.5$ times the J/K builds of MS-SR1, which is the cheapest method on each of these instances.
On valinomycin, our control test of organic chemistry, all methods reach a minimum, plain DIIS within $13$ to $16$ J/K builds and MS-SR1 within $12$ to $15$. That is, even for this system---arguably the simplest of those in \Cref{fig:heatmap}---a quasi-Newton method is as inexpensive as, or even cheaper than, standard DIIS.\\

On two instances---cyanocobalamin and the triplet hemocyanin model---none of the DIIS-based calculations converges with the PBE $xc$ functional.
The stable solutions reached by ARH and MS-SR1 instead are found to violate the Aufbau principle within a spin channel, with a gap between the highest occupied and lowest unoccupied molecular orbital (HOMO--LUMO) of about $-1.5\times10^{-5}$~\Eh{} and $-1.5\times10^{-3}$~\Eh{}, respectively.
Unlike for HF, where the ground state always obeys the Aufbau principle,\cite{Bach1994} approximate functionals need not converge onto a minimum with integer occupations.\cite{Woods2019}
DIIS rebuilds the occupations by the Aufbau principle in every iteration and therefore has no fixed point at such a minimum, whereas a direct energy minimization can instead reach it.
For hemocyanin with BP86, \citeref{HelmichParis2021} likewise found a minimum with a negative HOMO--LUMO gap within a spin channel (with DIIS again diverging).
Whether these minima are the lowest ones has not been established; what remains true, though, is the fact that they are stable minima that DIIS cannot reach.

\section{Summary and Conclusions}\label{sec:summary}

Replacing the asymmetric Broyden update of ARH with the MS-SR1 counterpart restores the symmetric trust region framework, for HF and KS-DFT alike, without sacrificing the exact secant information that makes ARH efficient.
The result is the robustness of second-order methods at first-order cost.
Like DIIS, MS-SR1 requires no Hessian linear transformations during an SCF optimization, which makes it substantially cheaper and more scalable than the exact Hessian.
Its Coulomb and exchange responses are both taken from the Fock builds that the optimization performs anyway, and the update thus comes at a minimal computational overhead.
It was the cheapest of all methods on about three quarters of the benchmark instances and on $95\%$ of the large system instances.
Converged tightly, its history moreover samples the negative curvature itself, rendering stability checks redundant and making tightly converged stable minima cost less than loosely converged ones supported by said checks.
This restores what trust region methods are designed for in the first place, namely to reach a minimum on their own account rather than relying on subsequent stability checks.
Tight convergence is thus the most efficient use of the curvature information already accumulated during the optimization, more so than if this is spent on preconditioning such a check.\\

The calculations on larger molecules demonstrate that the failures of DIIS are not confined to pathological benchmarks.
Run as SCF calculations routinely are, DIIS and four widely used convergence aids---each with the defaults of a major software package---converged to saddle points in more than a fifth of all calculations and failed to converge in another fifth.
A converged saddle point, sometimes more than $100$~kcal/mol above the minimum, carries no warning.
It looks like any other SCF solution, and every property computed from it inherits the error whenever no stability check is performed, as is common in routine applications.
Neither restarts nor convergence aids remedy this.
MS-SR1, in contrast, converged onto stable minima everywhere DIIS failed or found saddle points.
It was moreover far cheaper than DIIS on average, and on the larger molecules never more expensive.
DIIS thus offers no advantage that would justify these risks, and we see no rational reasons to continue using the method going forward, recommending instead MS-SR1 within a trust region framework as a new and robust default for a variety of different types of SCF calculations.\\

The benefits that come with the MS-SR1 update are not limited to applications within restricted and unrestricted HF and KS-DFT.
The existing extensions of ARH to nuclear-electronic,\cite{Feldmann2023} grand-canonical ensemble~\cite{Zhang2026a}, two-component relativistic~\cite{Holzer2026}, and restricted open-shell~\cite{Zhang2026} references are all candidates for replacing their asymmetric update by MS-SR1.
Furthermore, the direct optimization of excited states, which targets saddle points of a prescribed order rather than stable minima, already uses limited-memory SR1 updates.\cite{Levi2020, Ivanov2021, Schmerwitz2023}
For these applications, the gradient and Hessian of SCF theory are shared, and the MS-SR1 update may carry over relatively unchanged, adding exact multisecant information and curvature bounded by the exact kernels.
In complete active space SCF (CASSCF) methods~\cite{Roos1980}, the inactive and active Fock matrices respond to their densities through the same Coulomb and exchange kernels as here, while the remaining two-electron terms of the active space and the coupling to the configuration interaction (CI) coefficients could be defined to take the place of the non-linear $xc$ response discussed in the present work, with its own skipping criterion and dedicated trust region window (cf. \Cref{sec:nonlinear}).
Quasi-Newton approaches to MCSCF orbital optimization have previously used BFGS-type updates,\cite{Chaban1997, Kreplin2020} whose positive definiteness cannot represent the negative curvature that distinguishes a saddle point, whereas MS-SR1 retains it.
Finally, we note how a similar structure is shared by orbital-optimized correlation methods,\cite{Krylov1998, Lochan2007, Bozkaya2011} whose orbital gradients are built from generalized Fock matrices.
Since the gradients and Hessians of these differ from those of SCF theory, the update has to be rederived for each.
For each of the possible future extensions of MS-SR1 listed here, our \otr{} library constitutes a suitable and flexible vehicle for implementing and applying these. We are currently working on extensions of MS-SR1 to both ROHF and CASSCF.\\

Within SCF theory, a more comprehensive statistical comparison with other approaches to orbital optimization at first-order cost, such as quasi-Newton updates of the orbital rotation parameters\cite{HeadGordon1988, Fischer1992, Chaban1997, VanVoorhis2002, Ivanov2021a, Slattery2024, Burton2025}, but also the recent subspace gradient-enhanced Kriging (S-GEK) method,\cite{Sethio2024, FdezGalvan2025} is a natural next step.
A truly sophisticated approximate Hessian, moreover, can potentially also remain useful after the actual SCF calculation has converged.
The coupled-perturbed SCF equations for static properties, e.g., polarizabilities and geometric Hessians,\cite{Gerratt1968, Pople1979} but also the $Z$-vector equations for analytical gradients~\cite{Handy1984}, are all linear systems with the same formal structure as that of our preconditioned stability analysis.
We here speculate that these can thus be preconditioned in much the same way, reducing the number of exact Hessian linear transformations---and with it the number of J/K builds---required, and this represents another research direction that we are currently focused on in our group.\\

To accompany the present work, we are making MS-SR1 (alongside all other Hessian updates of \Cref{tab:multisecant_methods}, incl. our optimized implementation of ARH) available to existing SCF programs through the \otr{} library.
Not only does MS-SR1 offer unprecedented efficiency and robustness, but its natural formulation in the OAO basis---with a preconditioner that admits sparse approximations---may furthermore pave the way towards linear-scaling SCF and applications concerned with increasingly more extended systems.
Flawed convergence onto saddle points should no longer pose an implicit risk to SCF calculations, nor should the traditional high computational cost of second-order methods stay accepted and prohibit orbital optimizations that are both large in scale and yet safe in a numerical sense.
Beyond the existing interfaces from \otr{} to, e.g., {\texttt{PySCF}}~\cite{Sun2018, Sun2020, Sun2026} and {\texttt{Psi4}}~\cite{Smith2020}, we are currently in the process of optimizing our MS-SR1 implementation even further to allow for larger applications with {\texttt{GPU4PySCF}} as the host program for supplying electronic-structure kernels~\cite{Li2025}.

\section*{Acknowledgments}

JG and JJE acknowledge financial support from the Independent Research Fund Denmark under project no. 10.46540/2064-00007B as well as the Novo Nordisk Foundation under project no. NNF25OC0102951.
The authors both thank Susi Lehtola (University of Helsinki) and Ida-Marie H{\o}yvik (Norwegian University of Science and Technology) for helpful discussions on the ARH method.
Parts of the development of the present work used Anthropic's Claude Code (models Claude Opus 5 and 5.5) for algorithmic discussions, programming, testing, data analysis, as well as figure and manuscript preparation.
The authors directed the work, verified all derivations and results, and they remain fully responsible for its scientific content.

\section*{Supporting Information}

The Supporting Information (SI) contains the following: general notation (Section~S1); properties of the commutator superoperator (Section~S2); derivation of the gradient and the exact Hessian, including a suitable packing convention (Section~S3); basis covariance of the derivation and our treatment of the OAO and MO bases (Section~S4); details of the ARH approximation, including its collapse onto the parameter space and the conditioning of the density history (Section~S5); treatment of restricted and unrestricted references, including a comparison with \citeref{Feldmann2023} (Section~S6); details of the symmetric updates, including their inertia (Section~S7); the linear and non-linear contributions for KS-DFT, including the window on the non-linear history (Section~S8); the inversion of the curvature matrix in MS-SR1, including the Nystr{\"o}m form of its linear part and the skipping criterion of its non-linear part (Section~S9); a detailed comparison with the density-mixing literature (Section~S10); details of the implementation, including the inverse of the approximate Hessian, the trust region solver (including the hard case, the augmented Hessian approach, and existing ARH implementations), the convergence to numerical precision, and the preconditioned stability analysis (Section~S11); results in the MO basis (Section~S12); HF results with very tight convergence thresholds (Section~S13); converged solutions relative to the lowest energy found for each instance in the respective basis (Section~S14); and structures of the large systems in \Cref{sec:comp_large_systems} as well as settings for the convergence aids used in \Cref{sec:scalability} (Section~S15).

\section*{Data Availability}

\otr{} and its interface to {\texttt{PySCF}} are openly available at \url{https://github.com/eriksen-lab/opentrustregion} and \url{https://github.com/eriksen-lab/pyscf_opentrustregion}, respectively.
An archive on Zenodo, \url{https://doi.org/10.5281/zenodo.24139882}, contains the versions of both codes used in this work together with our reproduction of the original ARH, all structures, the run, analysis, and plotting scripts, the raw output of every calculation, and the per-calculation data underlying all figures.
All other data supporting the findings of this study are available within the article and its Supporting Information.

\newpage

\providecommand{\latin}[1]{#1}
\makeatletter
\providecommand{\doi}
  {\begingroup\let\do\@makeother\dospecials
  \catcode`\{=1 \catcode`\}=2 \doi@aux}
\providecommand{\doi@aux}[1]{\endgroup\texttt{#1}}
\makeatother
\providecommand*\mcitethebibliography{\thebibliography}
\csname @ifundefined\endcsname{endmcitethebibliography}
  {\let\endmcitethebibliography\endthebibliography}{}


\begin{mcitethebibliography}{147}
\providecommand*\natexlab[1]{#1}
\providecommand*\mciteSetBstSublistMode[1]{}
\providecommand*\mciteSetBstMaxWidthForm[2]{}
\providecommand*\mciteBstWouldAddEndPuncttrue
  {\def\EndOfBibitem{\unskip.}}
\providecommand*\mciteBstWouldAddEndPunctfalse
  {\let\EndOfBibitem\relax}
\providecommand*\mciteSetBstMidEndSepPunct[3]{}
\providecommand*\mciteSetBstSublistLabelBeginEnd[3]{}
\providecommand*\EndOfBibitem{}
\mciteSetBstSublistMode{f}
\mciteSetBstMaxWidthForm{subitem}{(\alph{mcitesubitemcount})}
\mciteSetBstSublistLabelBeginEnd
  {\mcitemaxwidthsubitemform\space}
  {\relax}
  {\relax}

\bibitem[Lehtola \latin{et~al.}(2020)Lehtola, Blockhuys, and
  Van~Alsenoy]{Lehtola2020}
Lehtola,~S.; Blockhuys,~F.; Van~Alsenoy,~C. An Overview of Self-Consistent
  Field Calculations within Finite Basis Sets. \emph{Molecules} \textbf{2020},
  \emph{25}, 1218\relax
\mciteBstWouldAddEndPuncttrue
\mciteSetBstMidEndSepPunct{\mcitedefaultmidpunct}
{\mcitedefaultendpunct}{\mcitedefaultseppunct}\relax
\EndOfBibitem
\bibitem[Fock(1930)]{Fock1930}
Fock,~V. Näherungsmethode {z}ur Lösung {d}es Quantenmechanischen
  Mehrkörperproblems. \emph{Z. Phys.} \textbf{1930}, \emph{61}, 126--148\relax
\mciteBstWouldAddEndPuncttrue
\mciteSetBstMidEndSepPunct{\mcitedefaultmidpunct}
{\mcitedefaultendpunct}{\mcitedefaultseppunct}\relax
\EndOfBibitem
\bibitem[Slater(1930)]{Slater1930}
Slater,~J.~C. Note on Hartree’s Method. \emph{Phys. Rev.} \textbf{1930},
  \emph{35}, 210--211\relax
\mciteBstWouldAddEndPuncttrue
\mciteSetBstMidEndSepPunct{\mcitedefaultmidpunct}
{\mcitedefaultendpunct}{\mcitedefaultseppunct}\relax
\EndOfBibitem
\bibitem[Roothaan(1951)]{Roothaan1951}
Roothaan,~C. C.~J. New Developments in Molecular Orbital Theory. \emph{Rev.
  Mod. Phys.} \textbf{1951}, \emph{23}, 69--89\relax
\mciteBstWouldAddEndPuncttrue
\mciteSetBstMidEndSepPunct{\mcitedefaultmidpunct}
{\mcitedefaultendpunct}{\mcitedefaultseppunct}\relax
\EndOfBibitem
\bibitem[Hall(1951)]{Hall1951}
Hall,~G.~G. The Molecular Orbital Theory of Chemical Valency {VIII}. A Method
  of Calculating Ionization Potentials. \emph{Proc. R. Soc. A} \textbf{1951},
  \emph{205}, 541--552\relax
\mciteBstWouldAddEndPuncttrue
\mciteSetBstMidEndSepPunct{\mcitedefaultmidpunct}
{\mcitedefaultendpunct}{\mcitedefaultseppunct}\relax
\EndOfBibitem
\bibitem[Hohenberg and Kohn(1964)Hohenberg, and Kohn]{Hohenberg1964}
Hohenberg,~P.; Kohn,~W. Inhomogeneous Electron Gas. \emph{Phys. Rev.}
  \textbf{1964}, \emph{136}, B864--B871\relax
\mciteBstWouldAddEndPuncttrue
\mciteSetBstMidEndSepPunct{\mcitedefaultmidpunct}
{\mcitedefaultendpunct}{\mcitedefaultseppunct}\relax
\EndOfBibitem
\bibitem[Kohn and Sham(1965)Kohn, and Sham]{Kohn1965}
Kohn,~W.; Sham,~L.~J. Self-Consistent Equations Including Exchange and
  Correlation Effects. \emph{Phys. Rev.} \textbf{1965}, \emph{140},
  A1133--A1138\relax
\mciteBstWouldAddEndPuncttrue
\mciteSetBstMidEndSepPunct{\mcitedefaultmidpunct}
{\mcitedefaultendpunct}{\mcitedefaultseppunct}\relax
\EndOfBibitem
\bibitem[Pulay(1980)]{Pulay1980}
Pulay,~P. Convergence Acceleration of Iterative Sequences. The Case of {SCF}
  Iteration. \emph{Chem. Phys. Lett.} \textbf{1980}, \emph{73}, 393--398\relax
\mciteBstWouldAddEndPuncttrue
\mciteSetBstMidEndSepPunct{\mcitedefaultmidpunct}
{\mcitedefaultendpunct}{\mcitedefaultseppunct}\relax
\EndOfBibitem
\bibitem[Pulay(1982)]{Pulay1982}
Pulay,~P. Improved {SCF} Convergence Acceleration. \emph{J. Comput. Chem.}
  \textbf{1982}, \emph{3}, 556--560\relax
\mciteBstWouldAddEndPuncttrue
\mciteSetBstMidEndSepPunct{\mcitedefaultmidpunct}
{\mcitedefaultendpunct}{\mcitedefaultseppunct}\relax
\EndOfBibitem
\bibitem[Thøgersen \latin{et~al.}(2004)Thøgersen, Olsen, Yeager, Jørgensen,
  Sałek, and Helgaker]{Thoegersen2004a}
Thøgersen,~L.; Olsen,~J.; Yeager,~D.; Jørgensen,~P.; Sałek,~P.; Helgaker,~T.
  The Trust-Region Self-Consistent Field Method: Towards a Black-Box
  Optimization in Hartree–Fock and Kohn–Sham Theories. \emph{J. Chem.
  Phys.} \textbf{2004}, \emph{121}, 16--27\relax
\mciteBstWouldAddEndPuncttrue
\mciteSetBstMidEndSepPunct{\mcitedefaultmidpunct}
{\mcitedefaultendpunct}{\mcitedefaultseppunct}\relax
\EndOfBibitem
\bibitem[Woods \latin{et~al.}(2019)Woods, Payne, and Hasnip]{Woods2019}
Woods,~N.~D.; Payne,~M.~C.; Hasnip,~P.~J. Computing the Self-Consistent Field
  in Kohn–Sham Density Functional Theory. \emph{J. Phys. Condens. Matter}
  \textbf{2019}, \emph{31}, 453001\relax
\mciteBstWouldAddEndPuncttrue
\mciteSetBstMidEndSepPunct{\mcitedefaultmidpunct}
{\mcitedefaultendpunct}{\mcitedefaultseppunct}\relax
\EndOfBibitem
\bibitem[Neese(2025)]{Neese2025}
Neese,~F. Response of a General Restricted Open-Shell Hartree–Fock Wave
  Function. I: Formalism, Analytic Gradients, and Electric and Magnetic
  Response Properties. \emph{J. Phys. Chem. A} \textbf{2025}, \emph{129},
  9810--9828\relax
\mciteBstWouldAddEndPuncttrue
\mciteSetBstMidEndSepPunct{\mcitedefaultmidpunct}
{\mcitedefaultendpunct}{\mcitedefaultseppunct}\relax
\EndOfBibitem
\bibitem[Seeger and Pople(1977)Seeger, and Pople]{Seeger1977}
Seeger,~R.; Pople,~J.~A. Self-Consistent Molecular Orbital Methods. {XVIII}.
  Constraints and Stability in Hartree–Fock Theory. \emph{J. Chem. Phys.}
  \textbf{1977}, \emph{66}, 3045--3050\relax
\mciteBstWouldAddEndPuncttrue
\mciteSetBstMidEndSepPunct{\mcitedefaultmidpunct}
{\mcitedefaultendpunct}{\mcitedefaultseppunct}\relax
\EndOfBibitem
\bibitem[Bauernschmitt and Ahlrichs(1996)Bauernschmitt, and
  Ahlrichs]{Bauernschmitt1996}
Bauernschmitt,~R.; Ahlrichs,~R. Stability Analysis for Solutions of the Closed
  Shell Kohn–Sham Equation. \emph{J. Chem. Phys.} \textbf{1996}, \emph{104},
  9047--9052\relax
\mciteBstWouldAddEndPuncttrue
\mciteSetBstMidEndSepPunct{\mcitedefaultmidpunct}
{\mcitedefaultendpunct}{\mcitedefaultseppunct}\relax
\EndOfBibitem
\bibitem[Douady \latin{et~al.}(1980)Douady, Ellinger, Subra, and
  Levy]{Douady1980}
Douady,~J.; Ellinger,~Y.; Subra,~R.; Levy,~B. Exponential Transformation of
  Molecular Orbitals: A Quadratically Convergent {SCF} Procedure. I. General
  Formulation and Application to Closed-Shell Ground States. \emph{J. Chem.
  Phys.} \textbf{1980}, \emph{72}, 1452--1462\relax
\mciteBstWouldAddEndPuncttrue
\mciteSetBstMidEndSepPunct{\mcitedefaultmidpunct}
{\mcitedefaultendpunct}{\mcitedefaultseppunct}\relax
\EndOfBibitem
\bibitem[Bacskay(1981)]{Bacskay1981}
Bacskay,~G.~B. A Quadratically Convergent Hartree—Fock ({QC-SCF}) Method.
  Application to Closed Shell Systems. \emph{Chem. Phys.} \textbf{1981},
  \emph{61}, 385--404\relax
\mciteBstWouldAddEndPuncttrue
\mciteSetBstMidEndSepPunct{\mcitedefaultmidpunct}
{\mcitedefaultendpunct}{\mcitedefaultseppunct}\relax
\EndOfBibitem
\bibitem[Helgaker \latin{et~al.}(2000)Helgaker, Jørgensen, and
  Olsen]{Helgaker2000}
Helgaker,~T.; Jørgensen,~P.; Olsen,~J. \emph{Molecular Electronic-Structure
  Theory}; Wiley: Chichester, 2000\relax
\mciteBstWouldAddEndPuncttrue
\mciteSetBstMidEndSepPunct{\mcitedefaultmidpunct}
{\mcitedefaultendpunct}{\mcitedefaultseppunct}\relax
\EndOfBibitem
\bibitem[Conn \latin{et~al.}(2000)Conn, Gould, and Toint]{Conn2000}
Conn,~A.~R.; Gould,~N. I.~M.; Toint,~P.~L. \emph{Trust Region Methods}; Society
  for Industrial and Applied Mathematics, 2000\relax
\mciteBstWouldAddEndPuncttrue
\mciteSetBstMidEndSepPunct{\mcitedefaultmidpunct}
{\mcitedefaultendpunct}{\mcitedefaultseppunct}\relax
\EndOfBibitem
\bibitem[Jørgensen \latin{et~al.}(1983)Jørgensen, Swanstrøm, and
  Yeager]{Jorgensen1983}
Jørgensen,~P.; Swanstrøm,~P.; Yeager,~D.~L. Guaranteed Convergence in Ground
  State Multiconfigurational Self-Consistent Field Calculations. \emph{J. Chem.
  Phys.} \textbf{1983}, \emph{78}, 347--356\relax
\mciteBstWouldAddEndPuncttrue
\mciteSetBstMidEndSepPunct{\mcitedefaultmidpunct}
{\mcitedefaultendpunct}{\mcitedefaultseppunct}\relax
\EndOfBibitem
\bibitem[Jensen and Ågren(1986)Jensen, and Ågren]{Jensen1986}
Jensen,~H. J.~{\relax Aa}.; Ågren,~H. A Direct, Restricted-Step, Second-Order
  {MC} {SCF} Program for Large Scale Ab Initio Calculations. \emph{Chem. Phys.}
  \textbf{1986}, \emph{104}, 229--250\relax
\mciteBstWouldAddEndPuncttrue
\mciteSetBstMidEndSepPunct{\mcitedefaultmidpunct}
{\mcitedefaultendpunct}{\mcitedefaultseppunct}\relax
\EndOfBibitem
\bibitem[Sun(2016)]{Sun2016}
Sun,~Q. Co-Iterative Augmented Hessian Method for Orbital Optimization.
  arXiv:1610.08423, 2016\relax
\mciteBstWouldAddEndPuncttrue
\mciteSetBstMidEndSepPunct{\mcitedefaultmidpunct}
{\mcitedefaultendpunct}{\mcitedefaultseppunct}\relax
\EndOfBibitem
\bibitem[Nottoli \latin{et~al.}(2021)Nottoli, Gauss, and
  Lipparini]{Nottoli2021a}
Nottoli,~T.; Gauss,~J.; Lipparini,~F. A Black-Box, General Purpose Quadratic
  Self-Consistent Field Code with and without Cholesky Decomposition of the
  Two-Electron Integrals. \emph{Mol. Phys.} \textbf{2021}, \emph{119},
  e1974590\relax
\mciteBstWouldAddEndPuncttrue
\mciteSetBstMidEndSepPunct{\mcitedefaultmidpunct}
{\mcitedefaultendpunct}{\mcitedefaultseppunct}\relax
\EndOfBibitem
\bibitem[Helmich-Paris(2021)]{HelmichParis2021}
Helmich-Paris,~B. A Trust-Region Augmented Hessian Implementation for
  Restricted and Unrestricted Hartree–Fock and Kohn–Sham Methods. \emph{J.
  Chem. Phys.} \textbf{2021}, \emph{154}, 164104\relax
\mciteBstWouldAddEndPuncttrue
\mciteSetBstMidEndSepPunct{\mcitedefaultmidpunct}
{\mcitedefaultendpunct}{\mcitedefaultseppunct}\relax
\EndOfBibitem
\bibitem[Greiner \latin{et~al.}(2026)Greiner, Høyvik, Lehtola, and
  Eriksen]{Greiner2026}
Greiner,~J.; Høyvik,~I.-M.; Lehtola,~S.; Eriksen,~J.~J. A Reusable Library for
  Second-Order Orbital Optimization Using the Trust Region Method. \emph{J.
  Chem. Theory Comput.} \textbf{2026}, \emph{22}, 881--895\relax
\mciteBstWouldAddEndPuncttrue
\mciteSetBstMidEndSepPunct{\mcitedefaultmidpunct}
{\mcitedefaultendpunct}{\mcitedefaultseppunct}\relax
\EndOfBibitem
\bibitem[Head-Gordon and Pople(1988)Head-Gordon, and Pople]{HeadGordon1988}
Head-Gordon,~M.; Pople,~J.~A. Optimization of Wave Function and Geometry in the
  Finite Basis Hartree-Fock Method. \emph{J. Phys. Chem.} \textbf{1988},
  \emph{92}, 3063--3069\relax
\mciteBstWouldAddEndPuncttrue
\mciteSetBstMidEndSepPunct{\mcitedefaultmidpunct}
{\mcitedefaultendpunct}{\mcitedefaultseppunct}\relax
\EndOfBibitem
\bibitem[Fischer and Almlöf(1992)Fischer, and Almlöf]{Fischer1992}
Fischer,~T.~H.; Almlöf,~J. General Methods for Geometry and Wave Function
  Optimization. \emph{J. Phys. Chem.} \textbf{1992}, \emph{96},
  9768--9774\relax
\mciteBstWouldAddEndPuncttrue
\mciteSetBstMidEndSepPunct{\mcitedefaultmidpunct}
{\mcitedefaultendpunct}{\mcitedefaultseppunct}\relax
\EndOfBibitem
\bibitem[Chaban \latin{et~al.}(1997)Chaban, Schmidt, and Gordon]{Chaban1997}
Chaban,~G.; Schmidt,~M.~W.; Gordon,~M.~S. Approximate Second Order Method for
  Orbital Optimization of {SCF} and {MCSCF} Wavefunctions. \emph{Theor. Chem.
  Acc.} \textbf{1997}, \emph{97}, 88--95\relax
\mciteBstWouldAddEndPuncttrue
\mciteSetBstMidEndSepPunct{\mcitedefaultmidpunct}
{\mcitedefaultendpunct}{\mcitedefaultseppunct}\relax
\EndOfBibitem
\bibitem[Neese(2000)]{Neese2000}
Neese,~F. Approximate Second-Order {SCF} Convergence for Spin Unrestricted
  Wavefunctions. \emph{Chem. Phys. Lett.} \textbf{2000}, \emph{325},
  93--98\relax
\mciteBstWouldAddEndPuncttrue
\mciteSetBstMidEndSepPunct{\mcitedefaultmidpunct}
{\mcitedefaultendpunct}{\mcitedefaultseppunct}\relax
\EndOfBibitem
\bibitem[van Voorhis and Head-Gordon(2002)van Voorhis, and
  Head-Gordon]{VanVoorhis2002}
van Voorhis,~T.; Head-Gordon,~M. A Geometric Approach to Direct Minimization.
  \emph{Mol. Phys.} \textbf{2002}, \emph{100}, 1713--1721\relax
\mciteBstWouldAddEndPuncttrue
\mciteSetBstMidEndSepPunct{\mcitedefaultmidpunct}
{\mcitedefaultendpunct}{\mcitedefaultseppunct}\relax
\EndOfBibitem
\bibitem[Høst \latin{et~al.}(2008)Høst, Olsen, Jansík, Thøgersen,
  Jørgensen, and Helgaker]{Hoest2008}
Høst,~S.; Olsen,~J.; Jansík,~B.; Thøgersen,~L.; Jørgensen,~P.; Helgaker,~T.
  The Augmented Roothaan–Hall Method for Optimizing Hartree–Fock and
  Kohn–Sham Density Matrices. \emph{J. Chem. Phys.} \textbf{2008},
  \emph{129}, 124106\relax
\mciteBstWouldAddEndPuncttrue
\mciteSetBstMidEndSepPunct{\mcitedefaultmidpunct}
{\mcitedefaultendpunct}{\mcitedefaultseppunct}\relax
\EndOfBibitem
\bibitem[Høst \latin{et~al.}(2008)Høst, Jansík, Olsen, Jørgensen, Reine,
  and Helgaker]{Hoest2008a}
Høst,~S.; Jansík,~B.; Olsen,~J.; Jørgensen,~P.; Reine,~S.; Helgaker,~T. A
  Ground-State-Directed Optimization Scheme for the Kohn–Sham Energy.
  \emph{Phys. Chem. Chem. Phys.} \textbf{2008}, \emph{10}, 5344--5348\relax
\mciteBstWouldAddEndPuncttrue
\mciteSetBstMidEndSepPunct{\mcitedefaultmidpunct}
{\mcitedefaultendpunct}{\mcitedefaultseppunct}\relax
\EndOfBibitem
\bibitem[Feldmann \latin{et~al.}(2023)Feldmann, Baiardi, and
  Reiher]{Feldmann2023}
Feldmann,~R.; Baiardi,~A.; Reiher,~M. Second-Order Self-Consistent Field
  Algorithms: From Classical to Quantum Nuclei. \emph{J. Chem. Theory Comput.}
  \textbf{2023}, \emph{19}, 856--873\relax
\mciteBstWouldAddEndPuncttrue
\mciteSetBstMidEndSepPunct{\mcitedefaultmidpunct}
{\mcitedefaultendpunct}{\mcitedefaultseppunct}\relax
\EndOfBibitem
\bibitem[Zhang and Chen(2026)Zhang, and Chen]{Zhang2026a}
Zhang,~Y.; Chen,~J. Optimization of Grand-Canonical Self-Consistent Field
  across Manifolds with Varying Occupation Spaces. \emph{J. Chem. Theory
  Comput.} \textbf{2026}, \emph{22}, 896--911\relax
\mciteBstWouldAddEndPuncttrue
\mciteSetBstMidEndSepPunct{\mcitedefaultmidpunct}
{\mcitedefaultendpunct}{\mcitedefaultseppunct}\relax
\EndOfBibitem
\bibitem[Holzer and Franzke(2026)Holzer, and Franzke]{Holzer2026}
Holzer,~C.; Franzke,~Y.~J. Relativistic Kohn--Sham Theory of Paramagnetic
  Magnetic-Resonance Properties. arXiv:2611.03170, 2026\relax
\mciteBstWouldAddEndPuncttrue
\mciteSetBstMidEndSepPunct{\mcitedefaultmidpunct}
{\mcitedefaultendpunct}{\mcitedefaultseppunct}\relax
\EndOfBibitem
\bibitem[Nocedal(1980)]{Nocedal1980}
Nocedal,~J. Updating Quasi-Newton Matrices with Limited Storage. \emph{Math.
  Comput.} \textbf{1980}, \emph{35}, 773--782\relax
\mciteBstWouldAddEndPuncttrue
\mciteSetBstMidEndSepPunct{\mcitedefaultmidpunct}
{\mcitedefaultendpunct}{\mcitedefaultseppunct}\relax
\EndOfBibitem
\bibitem[Liu and Nocedal(1989)Liu, and Nocedal]{Liu1989}
Liu,~D.~C.; Nocedal,~J. On the Limited Memory {BFGS} Method for Large Scale
  Optimization. \emph{Math. Program.} \textbf{1989}, \emph{45}, 503--528\relax
\mciteBstWouldAddEndPuncttrue
\mciteSetBstMidEndSepPunct{\mcitedefaultmidpunct}
{\mcitedefaultendpunct}{\mcitedefaultseppunct}\relax
\EndOfBibitem
\bibitem[Zhang and Yang(2026)Zhang, and Yang]{Zhang2026}
Zhang,~Y.; Yang,~J. Augmented Roothaan-Hall Hessian Applied to Spin-Restricted
  Open-Shell Density Functional Theory. \emph{J. Chem. Theory Comput.}
  \textbf{2026}, \emph{22}, 11319--11330\relax
\mciteBstWouldAddEndPuncttrue
\mciteSetBstMidEndSepPunct{\mcitedefaultmidpunct}
{\mcitedefaultendpunct}{\mcitedefaultseppunct}\relax
\EndOfBibitem
\bibitem[Sałek \latin{et~al.}(2007)Sałek, Høst, Thøgersen, Jørgensen,
  Manninen, Olsen, Jansík, Reine, Pawłowski, Tellgren, Helgaker, and
  Coriani]{Salek2007}
Sałek,~P.; Høst,~S.; Thøgersen,~L.; Jørgensen,~P.; Manninen,~P.; Olsen,~J.;
  Jansík,~B.; Reine,~S.; Pawłowski,~F.; Tellgren,~E. \latin{et~al.}
  Linear-Scaling Implementation of Molecular Electronic Self-Consistent Field
  Theory. \emph{J. Chem. Phys.} \textbf{2007}, \emph{126}, 114110\relax
\mciteBstWouldAddEndPuncttrue
\mciteSetBstMidEndSepPunct{\mcitedefaultmidpunct}
{\mcitedefaultendpunct}{\mcitedefaultseppunct}\relax
\EndOfBibitem
\bibitem[Nocedal and Wright(2006)Nocedal, and Wright]{Nocedal2006}
Nocedal,~J.; Wright,~S.~J. \emph{Numerical Optimization}; Springer New York,
  2006\relax
\mciteBstWouldAddEndPuncttrue
\mciteSetBstMidEndSepPunct{\mcitedefaultmidpunct}
{\mcitedefaultendpunct}{\mcitedefaultseppunct}\relax
\EndOfBibitem
\bibitem[Werner and Meyer(1980)Werner, and Meyer]{Werner1980}
Werner,~H.-J.; Meyer,~W. A Quadratically Convergent
  Multiconfiguration–Self-Consistent Field Method with Simultaneous
  Optimization of Orbitals and {CI} Coefficients. \emph{J. Chem. Phys.}
  \textbf{1980}, \emph{73}, 2342--2356\relax
\mciteBstWouldAddEndPuncttrue
\mciteSetBstMidEndSepPunct{\mcitedefaultmidpunct}
{\mcitedefaultendpunct}{\mcitedefaultseppunct}\relax
\EndOfBibitem
\bibitem[Siegbahn \latin{et~al.}(1981)Siegbahn, Almlöf, Heiberg, and
  Roos]{Siegbahn1981}
Siegbahn,~P. E.~M.; Almlöf,~J.; Heiberg,~A.; Roos,~B.~O. The Complete Active
  Space {SCF} ({CASSCF}) Method in a {N}ewton--{R}aphson Formulation with
  Application to the {HNO} Molecule. \emph{J. Chem. Phys.} \textbf{1981},
  \emph{74}, 2384--2396\relax
\mciteBstWouldAddEndPuncttrue
\mciteSetBstMidEndSepPunct{\mcitedefaultmidpunct}
{\mcitedefaultendpunct}{\mcitedefaultseppunct}\relax
\EndOfBibitem
\bibitem[Lanczos(1950)]{Lanczos1950}
Lanczos,~C. An Iteration Method for the Solution of the Eigenvalue Problem of
  Linear Differential and Integral Operators. \emph{J. Res. Natl. Bur. Stand.}
  \textbf{1950}, \emph{45}, 255--282\relax
\mciteBstWouldAddEndPuncttrue
\mciteSetBstMidEndSepPunct{\mcitedefaultmidpunct}
{\mcitedefaultendpunct}{\mcitedefaultseppunct}\relax
\EndOfBibitem
\bibitem[Lengsfield(1980)]{Lengsfield1980}
Lengsfield,~B.~H. General Second Order {MCSCF} Theory: A Density Matrix
  Directed Algorithm. \emph{J. Chem. Phys.} \textbf{1980}, \emph{73},
  382--390\relax
\mciteBstWouldAddEndPuncttrue
\mciteSetBstMidEndSepPunct{\mcitedefaultmidpunct}
{\mcitedefaultendpunct}{\mcitedefaultseppunct}\relax
\EndOfBibitem
\bibitem[Steihaug(1983)]{Steihaug1983}
Steihaug,~T. The Conjugate Gradient Method and Trust Regions in Large Scale
  Optimization. \emph{SIAM J. Numer. Anal.} \textbf{1983}, \emph{20},
  626--637\relax
\mciteBstWouldAddEndPuncttrue
\mciteSetBstMidEndSepPunct{\mcitedefaultmidpunct}
{\mcitedefaultendpunct}{\mcitedefaultseppunct}\relax
\EndOfBibitem
\bibitem[Jensen and Jørgensen(1984)Jensen, and Jørgensen]{Jensen1984}
Jensen,~H. J.~{\relax Aa}.; Jørgensen,~P. A Direct Approach to Second-Order
  {MCSCF} Calculations Using a Norm Extended Optimization Scheme. \emph{J.
  Chem. Phys.} \textbf{1984}, \emph{80}, 1204--1214\relax
\mciteBstWouldAddEndPuncttrue
\mciteSetBstMidEndSepPunct{\mcitedefaultmidpunct}
{\mcitedefaultendpunct}{\mcitedefaultseppunct}\relax
\EndOfBibitem
\bibitem[Gould \latin{et~al.}(1999)Gould, Lucidi, Roma, and Toint]{Gould1999}
Gould,~N. I.~M.; Lucidi,~S.; Roma,~M.; Toint,~P.~L. Solving the Trust-Region
  Subproblem Using the Lanczos Method. \emph{SIAM J. Optim.} \textbf{1999},
  \emph{9}, 504--525\relax
\mciteBstWouldAddEndPuncttrue
\mciteSetBstMidEndSepPunct{\mcitedefaultmidpunct}
{\mcitedefaultendpunct}{\mcitedefaultseppunct}\relax
\EndOfBibitem
\bibitem[Sorensen(1982)]{Sorensen1982}
Sorensen,~D.~C. Newton’s Method with a Model Trust Region Modification.
  \emph{SIAM J. Numer. Anal.} \textbf{1982}, \emph{19}, 409--426\relax
\mciteBstWouldAddEndPuncttrue
\mciteSetBstMidEndSepPunct{\mcitedefaultmidpunct}
{\mcitedefaultendpunct}{\mcitedefaultseppunct}\relax
\EndOfBibitem
\bibitem[Moré and Sorensen(1983)Moré, and Sorensen]{More1983}
Moré,~J.~J.; Sorensen,~D.~C. Computing a Trust Region Step. \emph{SIAM J. Sci.
  Stat. Comput.} \textbf{1983}, \emph{4}, 553--572\relax
\mciteBstWouldAddEndPuncttrue
\mciteSetBstMidEndSepPunct{\mcitedefaultmidpunct}
{\mcitedefaultendpunct}{\mcitedefaultseppunct}\relax
\EndOfBibitem
\bibitem[Byrd \latin{et~al.}(1996)Byrd, Khalfan, and Schnabel]{Byrd1996}
Byrd,~R.~H.; Khalfan,~H.~F.; Schnabel,~R.~B. Analysis of a Symmetric Rank-One
  Trust Region Method. \emph{SIAM J. Optim.} \textbf{1996}, \emph{6},
  1025--1039\relax
\mciteBstWouldAddEndPuncttrue
\mciteSetBstMidEndSepPunct{\mcitedefaultmidpunct}
{\mcitedefaultendpunct}{\mcitedefaultseppunct}\relax
\EndOfBibitem
\bibitem[Thouless(1960)]{Thouless1960}
Thouless,~D.~J. Stability Conditions and Nuclear Rotations in the Hartree-Fock
  Theory. \emph{Nucl. Phys.} \textbf{1960}, \emph{21}, 225--232\relax
\mciteBstWouldAddEndPuncttrue
\mciteSetBstMidEndSepPunct{\mcitedefaultmidpunct}
{\mcitedefaultendpunct}{\mcitedefaultseppunct}\relax
\EndOfBibitem
\bibitem[Čížek and Paldus(1967)Čížek, and Paldus]{Cizek1967}
Čížek,~J.; Paldus,~J. Stability Conditions for the Solutions of the
  Hartree-Fock Equations for Atomic and Molecular Systems. Application to the
  Pi-Electron Model of Cyclic Polyenes. \emph{J. Chem. Phys.} \textbf{1967},
  \emph{47}, 3976--3985\relax
\mciteBstWouldAddEndPuncttrue
\mciteSetBstMidEndSepPunct{\mcitedefaultmidpunct}
{\mcitedefaultendpunct}{\mcitedefaultseppunct}\relax
\EndOfBibitem
\bibitem[Köhn and Tajti(2007)Köhn, and Tajti]{Koehn2007}
Köhn,~A.; Tajti,~A. Can Coupled-Cluster Theory Treat Conical Intersections?
  \emph{J. Chem. Phys.} \textbf{2007}, \emph{127}, 044105\relax
\mciteBstWouldAddEndPuncttrue
\mciteSetBstMidEndSepPunct{\mcitedefaultmidpunct}
{\mcitedefaultendpunct}{\mcitedefaultseppunct}\relax
\EndOfBibitem
\bibitem[Kjønstad \latin{et~al.}(2017)Kjønstad, Myhre, Martínez, and
  Koch]{Kjoenstad2017}
Kjønstad,~E.~F.; Myhre,~R.~H.; Martínez,~T.~J.; Koch,~H. Crossing Conditions
  in Coupled Cluster Theory. \emph{J. Chem. Phys.} \textbf{2017}, \emph{147},
  164105\relax
\mciteBstWouldAddEndPuncttrue
\mciteSetBstMidEndSepPunct{\mcitedefaultmidpunct}
{\mcitedefaultendpunct}{\mcitedefaultseppunct}\relax
\EndOfBibitem
\bibitem[Schnabel(1983)]{Schnabel1983}
Schnabel,~R.~B. \emph{Quasi-Newton Methods Using Multiple Secant Equations};
  Technical Report CU-CS-247-83, 1983\relax
\mciteBstWouldAddEndPuncttrue
\mciteSetBstMidEndSepPunct{\mcitedefaultmidpunct}
{\mcitedefaultendpunct}{\mcitedefaultseppunct}\relax
\EndOfBibitem
\bibitem[Burdakov(1983)]{Burdakov1983}
Burdakov,~O.~P. Methods of the Secant Type for Systems of Equations with
  Symmetric Jacobian Matrix. \emph{Numer. Funct. Anal. Optim.} \textbf{1983},
  \emph{6}, 183--195\relax
\mciteBstWouldAddEndPuncttrue
\mciteSetBstMidEndSepPunct{\mcitedefaultmidpunct}
{\mcitedefaultendpunct}{\mcitedefaultseppunct}\relax
\EndOfBibitem
\bibitem[Burdakov \latin{et~al.}(2002)Burdakov, Martínez, and
  Pilotta]{Burdakov2002}
Burdakov,~O.~P.; Martínez,~J.~M.; Pilotta,~E.~A. A Limited-Memory Multipoint
  Symmetric Secant Method for Bound Constrained Optimization. \emph{Ann. Oper.
  Res.} \textbf{2002}, \emph{117}, 51--70\relax
\mciteBstWouldAddEndPuncttrue
\mciteSetBstMidEndSepPunct{\mcitedefaultmidpunct}
{\mcitedefaultendpunct}{\mcitedefaultseppunct}\relax
\EndOfBibitem
\bibitem[Gratton \latin{et~al.}(2015)Gratton, Malmedy, and Toint]{Gratton2015}
Gratton,~S.; Malmedy,~V.; Toint,~P. Quasi-Newton Updates with Weighted Secant
  Equations. \emph{Optim. Methods Softw.} \textbf{2015}, \emph{30},
  748--755\relax
\mciteBstWouldAddEndPuncttrue
\mciteSetBstMidEndSepPunct{\mcitedefaultmidpunct}
{\mcitedefaultendpunct}{\mcitedefaultseppunct}\relax
\EndOfBibitem
\bibitem[Boutet \latin{et~al.}(2020)Boutet, Haelterman, and
  Degroote]{Boutet2020}
Boutet,~N.; Haelterman,~R.; Degroote,~J. Secant Update Version of Quasi-Newton
  {PSB} with Weighted Multisecant Equations. \emph{Comput. Optim. Appl.}
  \textbf{2020}, \emph{75}, 441--466\relax
\mciteBstWouldAddEndPuncttrue
\mciteSetBstMidEndSepPunct{\mcitedefaultmidpunct}
{\mcitedefaultendpunct}{\mcitedefaultseppunct}\relax
\EndOfBibitem
\bibitem[Scieur \latin{et~al.}(2021)Scieur, Liu, Pumir, and Boumal]{Scieur2021}
Scieur,~D.; Liu,~L.; Pumir,~T.; Boumal,~N. Generalization of Quasi-Newton
  Methods: Application to Robust Symmetric Multisecant Updates. Proceedings of
  The 24th International Conference on Artificial Intelligence and Statistics.
  2021; pp 550--558\relax
\mciteBstWouldAddEndPuncttrue
\mciteSetBstMidEndSepPunct{\mcitedefaultmidpunct}
{\mcitedefaultendpunct}{\mcitedefaultseppunct}\relax
\EndOfBibitem
\bibitem[Boutet \latin{et~al.}(2022)Boutet, Degroote, and
  Haelterman]{Boutet2022}
Boutet,~N.; Degroote,~J.; Haelterman,~R. A Symmetric Grouped and Ordered
  Multi-Secant Quasi-Newton Update Formula. \emph{Optim. Methods Softw.}
  \textbf{2022}, \emph{37}, 1965--1986\relax
\mciteBstWouldAddEndPuncttrue
\mciteSetBstMidEndSepPunct{\mcitedefaultmidpunct}
{\mcitedefaultendpunct}{\mcitedefaultseppunct}\relax
\EndOfBibitem
\bibitem[Lee and Sun(2024)Lee, and Sun]{Lee2024}
Lee,~M.; Sun,~Y. Almost Multisecant {BFGS} Quasi-Newton Method. 2024 58th
  Asilomar Conference on Signals, Systems, and Computers. 2024; pp
  908--915\relax
\mciteBstWouldAddEndPuncttrue
\mciteSetBstMidEndSepPunct{\mcitedefaultmidpunct}
{\mcitedefaultendpunct}{\mcitedefaultseppunct}\relax
\EndOfBibitem
\bibitem[Lee and Sun(2025)Lee, and Sun]{Lee2025}
Lee,~M.; Sun,~Y. Advancing Multi-Secant Quasi-Newton Methods for General Convex
  Functions. arXiv:2504.07330, 2025\relax
\mciteBstWouldAddEndPuncttrue
\mciteSetBstMidEndSepPunct{\mcitedefaultmidpunct}
{\mcitedefaultendpunct}{\mcitedefaultseppunct}\relax
\EndOfBibitem
\bibitem[Powell(1970)]{Powell1970}
Powell,~M. J.~D. In \emph{Nonlinear Programming}; Rosen,~J.~B.,
  Mangasarian,~O.~L., Ritter,~K., Eds.; Academic Press, 1970; pp 31--65\relax
\mciteBstWouldAddEndPuncttrue
\mciteSetBstMidEndSepPunct{\mcitedefaultmidpunct}
{\mcitedefaultendpunct}{\mcitedefaultseppunct}\relax
\EndOfBibitem
\bibitem[Broyden(1967)]{Broyden1967}
Broyden,~C.~G. Quasi-Newton Methods and Their Application to Function
  Minimisation. \emph{Math. Comput.} \textbf{1967}, \emph{21}, 368--381\relax
\mciteBstWouldAddEndPuncttrue
\mciteSetBstMidEndSepPunct{\mcitedefaultmidpunct}
{\mcitedefaultendpunct}{\mcitedefaultseppunct}\relax
\EndOfBibitem
\bibitem[Murtagh and Sargent(1970)Murtagh, and Sargent]{Murtagh1970}
Murtagh,~B.~A.; Sargent,~R. W.~H. Computational Experience with Quadratically
  Convergent Minimisation Methods. \emph{Comput. J.} \textbf{1970}, \emph{13},
  185--194\relax
\mciteBstWouldAddEndPuncttrue
\mciteSetBstMidEndSepPunct{\mcitedefaultmidpunct}
{\mcitedefaultendpunct}{\mcitedefaultseppunct}\relax
\EndOfBibitem
\bibitem[Davidon(1991)]{Davidon1991}
Davidon,~W.~C. Variable Metric Method for Minimization. \emph{SIAM J. Optim.}
  \textbf{1991}, \emph{1}, 1--17\relax
\mciteBstWouldAddEndPuncttrue
\mciteSetBstMidEndSepPunct{\mcitedefaultmidpunct}
{\mcitedefaultendpunct}{\mcitedefaultseppunct}\relax
\EndOfBibitem
\bibitem[Byrd \latin{et~al.}(1994)Byrd, Nocedal, and Schnabel]{Byrd1994}
Byrd,~R.~H.; Nocedal,~J.; Schnabel,~R.~B. Representations of Quasi-Newton
  Matrices and Their Use in Limited Memory Methods. \emph{Math. Program.}
  \textbf{1994}, \emph{63}, 129--156\relax
\mciteBstWouldAddEndPuncttrue
\mciteSetBstMidEndSepPunct{\mcitedefaultmidpunct}
{\mcitedefaultendpunct}{\mcitedefaultseppunct}\relax
\EndOfBibitem
\bibitem[Nyström(1930)]{Nystroem1930}
Nyström,~E.~J. {Über die Praktische Auflösung von Integralgleichungen mit
  Anwendungen auf Randwertaufgaben}. \emph{Acta Math.} \textbf{1930},
  \emph{54}, 185--204\relax
\mciteBstWouldAddEndPuncttrue
\mciteSetBstMidEndSepPunct{\mcitedefaultmidpunct}
{\mcitedefaultendpunct}{\mcitedefaultseppunct}\relax
\EndOfBibitem
\bibitem[Williams and Seeger(2000)Williams, and Seeger]{Williams2000}
Williams,~C. K.~I.; Seeger,~M. Using the Nystr{\"o}m Method to Speed up Kernel
  Machines. Advances in Neural Information Processing Systems. Cambridge, MA,
  USA, 2000; pp 682--688\relax
\mciteBstWouldAddEndPuncttrue
\mciteSetBstMidEndSepPunct{\mcitedefaultmidpunct}
{\mcitedefaultendpunct}{\mcitedefaultseppunct}\relax
\EndOfBibitem
\bibitem[Aquilante \latin{et~al.}(2017)Aquilante, Delcey, Pedersen,
  Fdez.~Galván, and Lindh]{Aquilante2017}
Aquilante,~F.; Delcey,~M.~G.; Pedersen,~T.~B.; Fdez.~Galván,~I.; Lindh,~R.
  Inner Projection Techniques for the Low-Cost Handling of Two-Electron
  Integrals in Quantum Chemistry. \emph{Mol. Phys.} \textbf{2017}, \emph{115},
  2052--2064\relax
\mciteBstWouldAddEndPuncttrue
\mciteSetBstMidEndSepPunct{\mcitedefaultmidpunct}
{\mcitedefaultendpunct}{\mcitedefaultseppunct}\relax
\EndOfBibitem
\bibitem[Pedersen \latin{et~al.}(2024)Pedersen, Lehtola, Fdez.~Galván, and
  Lindh]{Pedersen2024}
Pedersen,~T.~B.; Lehtola,~S.; Fdez.~Galván,~I.; Lindh,~R. The Versatility of
  the Cholesky Decomposition in Electronic Structure Theory. \emph{Wiley
  Interdiscip. Rev.: Comput. Mol. Sci.} \textbf{2024}, \emph{14}, e1692\relax
\mciteBstWouldAddEndPuncttrue
\mciteSetBstMidEndSepPunct{\mcitedefaultmidpunct}
{\mcitedefaultendpunct}{\mcitedefaultseppunct}\relax
\EndOfBibitem
\bibitem[Helgaker(1992)]{Helgaker1992}
Helgaker,~T. In \emph{Lecture Notes in Quantum Chemistry}; Roos,~B.~O., Ed.;
  Lecture Notes in Chemistry; Springer Berlin Heidelberg, 1992; Vol.~58; pp
  295--324\relax
\mciteBstWouldAddEndPuncttrue
\mciteSetBstMidEndSepPunct{\mcitedefaultmidpunct}
{\mcitedefaultendpunct}{\mcitedefaultseppunct}\relax
\EndOfBibitem
\bibitem[Davidson(1975)]{Davidson1975}
Davidson,~E.~R. The Iterative Calculation of a Few of the Lowest Eigenvalues
  and Corresponding Eigenvectors of Large Real-Symmetric Matrices. \emph{J.
  Comput. Phys.} \textbf{1975}, \emph{17}, 87--94\relax
\mciteBstWouldAddEndPuncttrue
\mciteSetBstMidEndSepPunct{\mcitedefaultmidpunct}
{\mcitedefaultendpunct}{\mcitedefaultseppunct}\relax
\EndOfBibitem
\bibitem[Pople and Nesbet(1954)Pople, and Nesbet]{Pople1954}
Pople,~J.~A.; Nesbet,~R.~K. Self-Consistent Orbitals for Radicals. \emph{J.
  Chem. Phys.} \textbf{1954}, \emph{22}, 571--572\relax
\mciteBstWouldAddEndPuncttrue
\mciteSetBstMidEndSepPunct{\mcitedefaultmidpunct}
{\mcitedefaultendpunct}{\mcitedefaultseppunct}\relax
\EndOfBibitem
\bibitem[Löwdin(1950)]{Loewdin1950}
Löwdin,~P.-O. On the Non-Orthogonality Problem Connected with the Use of
  Atomic Wave Functions in the Theory of Molecules and Crystals. \emph{J. Chem.
  Phys.} \textbf{1950}, \emph{18}, 365--375\relax
\mciteBstWouldAddEndPuncttrue
\mciteSetBstMidEndSepPunct{\mcitedefaultmidpunct}
{\mcitedefaultendpunct}{\mcitedefaultseppunct}\relax
\EndOfBibitem
\bibitem[Slattery \latin{et~al.}(2024)Slattery, Surjuse, Peterson, Penchoff,
  and Valeev]{Slattery2024}
Slattery,~S.~A.; Surjuse,~K.~A.; Peterson,~C.~C.; Penchoff,~D.~A.;
  Valeev,~E.~F. Economical Quasi-Newton Unitary Optimization of Electronic
  Orbitals. \emph{Phys. Chem. Chem. Phys.} \textbf{2024}, \emph{26},
  6557--6573\relax
\mciteBstWouldAddEndPuncttrue
\mciteSetBstMidEndSepPunct{\mcitedefaultmidpunct}
{\mcitedefaultendpunct}{\mcitedefaultseppunct}\relax
\EndOfBibitem
\bibitem[Not()]{Note-1}
\Cref{eq:history_diffs,eq:exact_secant,eq:arh_projection,eq:arh_reuse,eq:arh_operator}
  correspond, in the present notation, to Eqs.~(28)--(32) of
  \citeref{Hoest2008}, including the sign convention of
  \Cref{eq:history_diffs}.\relax
\mciteBstWouldAddEndPunctfalse
\mciteSetBstMidEndSepPunct{\mcitedefaultmidpunct}
{}{\mcitedefaultseppunct}\relax
\EndOfBibitem
\bibitem[LSD(2020)]{LSDalton}
{LSDalton}, a Linear-Scaling Molecular Electronic Structure Program. Release
  v2020.0, 2020; \url{https://daltonprogram.org}\relax
\mciteBstWouldAddEndPuncttrue
\mciteSetBstMidEndSepPunct{\mcitedefaultmidpunct}
{\mcitedefaultendpunct}{\mcitedefaultseppunct}\relax
\EndOfBibitem
\bibitem[Broyden(1965)]{Broyden1965}
Broyden,~C.~G. A Class of Methods for Solving Nonlinear Simultaneous Equations.
  \emph{Math. Comput.} \textbf{1965}, \emph{19}, 577--593\relax
\mciteBstWouldAddEndPuncttrue
\mciteSetBstMidEndSepPunct{\mcitedefaultmidpunct}
{\mcitedefaultendpunct}{\mcitedefaultseppunct}\relax
\EndOfBibitem
\bibitem[Fang and Saad(2009)Fang, and Saad]{Fang2009}
Fang,~H.-r.; Saad,~Y. Two Classes of Multisecant Methods for Nonlinear
  Acceleration. \emph{Numer. Linear Algebra Appl.} \textbf{2009}, \emph{16},
  197--221\relax
\mciteBstWouldAddEndPuncttrue
\mciteSetBstMidEndSepPunct{\mcitedefaultmidpunct}
{\mcitedefaultendpunct}{\mcitedefaultseppunct}\relax
\EndOfBibitem
\bibitem[Rohwedder and Schneider(2011)Rohwedder, and Schneider]{Rohwedder2011}
Rohwedder,~T.; Schneider,~R. An Analysis for the {DIIS} Acceleration Method
  Used in Quantum Chemistry Calculations. \emph{J. Math. Chem.} \textbf{2011},
  \emph{49}, 1889--1914\relax
\mciteBstWouldAddEndPuncttrue
\mciteSetBstMidEndSepPunct{\mcitedefaultmidpunct}
{\mcitedefaultendpunct}{\mcitedefaultseppunct}\relax
\EndOfBibitem
\bibitem[Eyert(1996)]{Eyert1996}
Eyert,~V. A Comparative Study on Methods for Convergence Acceleration of
  Iterative Vector Sequences. \emph{J. Comput. Phys.} \textbf{1996},
  \emph{124}, 271--285\relax
\mciteBstWouldAddEndPuncttrue
\mciteSetBstMidEndSepPunct{\mcitedefaultmidpunct}
{\mcitedefaultendpunct}{\mcitedefaultseppunct}\relax
\EndOfBibitem
\bibitem[Dennis \latin{et~al.}(1981)Dennis, Gay, and Welsch]{Dennis1981}
Dennis,~J.~E.; Gay,~D.~M.; Welsch,~R.~E. An Adaptive Nonlinear Least-Squares
  Algorithm. \emph{ACM Trans. Math. Softw.} \textbf{1981}, \emph{7},
  348--368\relax
\mciteBstWouldAddEndPuncttrue
\mciteSetBstMidEndSepPunct{\mcitedefaultmidpunct}
{\mcitedefaultendpunct}{\mcitedefaultseppunct}\relax
\EndOfBibitem
\bibitem[Dennis \latin{et~al.}(1989)Dennis, Martinez, and Tapia]{Dennis1989}
Dennis,~J.~E.; Martinez,~H.~J.; Tapia,~R.~A. Convergence Theory for the
  Structured {BFGS} Secant Method with an Application to Nonlinear Least
  Squares. \emph{J. Optim. Theory Appl.} \textbf{1989}, \emph{61},
  161--178\relax
\mciteBstWouldAddEndPuncttrue
\mciteSetBstMidEndSepPunct{\mcitedefaultmidpunct}
{\mcitedefaultendpunct}{\mcitedefaultseppunct}\relax
\EndOfBibitem
\bibitem[Löwdin(1965)]{Loewdin1965}
Löwdin,~P.-O. Studies in Perturbation Theory. {X}. Lower Bounds to Energy
  Eigenvalues in Perturbation-Theory Ground State. \emph{Phys. Rev.}
  \textbf{1965}, \emph{139}, A357--A372\relax
\mciteBstWouldAddEndPuncttrue
\mciteSetBstMidEndSepPunct{\mcitedefaultmidpunct}
{\mcitedefaultendpunct}{\mcitedefaultseppunct}\relax
\EndOfBibitem
\bibitem[Löwdin(1971)]{Loewdin1971}
Löwdin,~P.-O. Some Properties of Inner Projections. \emph{Int. J. Quantum
  Chem.} \textbf{1971}, \emph{5}, 231--237\relax
\mciteBstWouldAddEndPuncttrue
\mciteSetBstMidEndSepPunct{\mcitedefaultmidpunct}
{\mcitedefaultendpunct}{\mcitedefaultseppunct}\relax
\EndOfBibitem
\bibitem[Conn \latin{et~al.}(1991)Conn, Gould, and Toint]{Conn1991}
Conn,~A.~R.; Gould,~N. I.~M.; Toint,~P.~L. Convergence of Quasi-Newton Matrices
  Generated by the Symmetric Rank One Update. \emph{Math. Program.}
  \textbf{1991}, \emph{50}, 177--195\relax
\mciteBstWouldAddEndPuncttrue
\mciteSetBstMidEndSepPunct{\mcitedefaultmidpunct}
{\mcitedefaultendpunct}{\mcitedefaultseppunct}\relax
\EndOfBibitem
\bibitem[Marks(2013)]{Marks2013}
Marks,~L.~D. Fixed-Point Optimization of Atoms and Density in {DFT}. \emph{J.
  Chem. Theory Comput.} \textbf{2013}, \emph{9}, 2786--2800\relax
\mciteBstWouldAddEndPuncttrue
\mciteSetBstMidEndSepPunct{\mcitedefaultmidpunct}
{\mcitedefaultendpunct}{\mcitedefaultseppunct}\relax
\EndOfBibitem
\bibitem[Marks(2021)]{Marks2021}
Marks,~L.~D. Predictive Mixing for Density Functional Theory (and Other
  Fixed-Point Problems). \emph{J. Chem. Theory Comput.} \textbf{2021},
  \emph{17}, 5715--5732\relax
\mciteBstWouldAddEndPuncttrue
\mciteSetBstMidEndSepPunct{\mcitedefaultmidpunct}
{\mcitedefaultendpunct}{\mcitedefaultseppunct}\relax
\EndOfBibitem
\bibitem[Hager(1989)]{Hager1989}
Hager,~W.~W. Updating the Inverse of a Matrix. \emph{SIAM Rev.} \textbf{1989},
  \emph{31}, 221--239\relax
\mciteBstWouldAddEndPuncttrue
\mciteSetBstMidEndSepPunct{\mcitedefaultmidpunct}
{\mcitedefaultendpunct}{\mcitedefaultseppunct}\relax
\EndOfBibitem
\bibitem[Høyvik \latin{et~al.}(2012)Høyvik, Jans{\'i}k, and
  Jørgensen]{Hoeyvik2012a}
Høyvik,~I.-M.; Jans{\'i}k,~B.; Jørgensen,~P. Trust Region Minimization of
  Orbital Localization Functions. \emph{J. Chem. Theory Comput.} \textbf{2012},
  \emph{8}, 3137--3146\relax
\mciteBstWouldAddEndPuncttrue
\mciteSetBstMidEndSepPunct{\mcitedefaultmidpunct}
{\mcitedefaultendpunct}{\mcitedefaultseppunct}\relax
\EndOfBibitem
\bibitem[Kuczyński and Woźniakowski(1992)Kuczyński, and
  Woźniakowski]{Kuczynski1992}
Kuczyński,~J.; Woźniakowski,~H. Estimating the Largest Eigenvalue by the
  Power and Lanczos Algorithms with a Random Start. \emph{SIAM J. Matrix Anal.
  Appl.} \textbf{1992}, \emph{13}, 1094--1122\relax
\mciteBstWouldAddEndPuncttrue
\mciteSetBstMidEndSepPunct{\mcitedefaultmidpunct}
{\mcitedefaultendpunct}{\mcitedefaultseppunct}\relax
\EndOfBibitem
\bibitem[Lee \latin{et~al.}(2016)Lee, Simchowitz, Jordan, and Recht]{Lee2016}
Lee,~J.~D.; Simchowitz,~M.; Jordan,~M.~I.; Recht,~B. Gradient Descent Only
  Converges to Minimizers. 29th Annual Conference on Learning Theory. Columbia
  University, New York, New York, USA, 2016; pp 1246--1257\relax
\mciteBstWouldAddEndPuncttrue
\mciteSetBstMidEndSepPunct{\mcitedefaultmidpunct}
{\mcitedefaultendpunct}{\mcitedefaultseppunct}\relax
\EndOfBibitem
\bibitem[Jin \latin{et~al.}(2017)Jin, Ge, Netrapalli, Kakade, and
  Jordan]{Jin2017}
Jin,~C.; Ge,~R.; Netrapalli,~P.; Kakade,~S.~M.; Jordan,~M.~I. How to Escape
  Saddle Points Efficiently. Proceedings of the 34th International Conference
  on Machine Learning. 2017; pp 1724--1732\relax
\mciteBstWouldAddEndPuncttrue
\mciteSetBstMidEndSepPunct{\mcitedefaultmidpunct}
{\mcitedefaultendpunct}{\mcitedefaultseppunct}\relax
\EndOfBibitem
\bibitem[Sun \latin{et~al.}(2018)Sun, Berkelbach, Blunt, Booth, Guo, Li, Liu,
  McClain, Sayfutyarova, Sharma, Wouters, and Chan]{Sun2018}
Sun,~Q.; Berkelbach,~T.~C.; Blunt,~N.~S.; Booth,~G.~H.; Guo,~S.; Li,~Z.;
  Liu,~J.; McClain,~J.~D.; Sayfutyarova,~E.~R.; Sharma,~S. \latin{et~al.}
  {PySCF}: The Python-Based Simulations of Chemistry Framework. \emph{Wiley
  Interdiscip. Rev.: Comput. Mol. Sci.} \textbf{2018}, \emph{8}, e1340\relax
\mciteBstWouldAddEndPuncttrue
\mciteSetBstMidEndSepPunct{\mcitedefaultmidpunct}
{\mcitedefaultendpunct}{\mcitedefaultseppunct}\relax
\EndOfBibitem
\bibitem[Sun \latin{et~al.}(2020)Sun, Zhang, Banerjee, Bao, Barbry, Blunt,
  Bogdanov, Booth, Chen, Cui, Eriksen, Gao, Guo, Hermann, Hermes, Koh, Koval,
  Lehtola, Li, Liu, Mardirossian, McClain, Motta, Mussard, Pham, Pulkin,
  Purwanto, Robinson, Ronca, Sayfutyarova, Scheurer, Schurkus, Smith, Sun, Sun,
  Upadhyay, Wagner, Wang, White, Whitfield, Williamson, Wouters, Yang, Yu, Zhu,
  Berkelbach, Sharma, Sokolov, and Chan]{Sun2020}
Sun,~Q.; Zhang,~X.; Banerjee,~S.; Bao,~P.; Barbry,~M.; Blunt,~N.~S.;
  Bogdanov,~N.~A.; Booth,~G.~H.; Chen,~J.; Cui,~Z.-H. \latin{et~al.}  Recent
  Developments in the {PySCF} Program Package. \emph{J. Chem. Phys.}
  \textbf{2020}, \emph{153}, 024109\relax
\mciteBstWouldAddEndPuncttrue
\mciteSetBstMidEndSepPunct{\mcitedefaultmidpunct}
{\mcitedefaultendpunct}{\mcitedefaultseppunct}\relax
\EndOfBibitem
\bibitem[Sun \latin{et~al.}(2026)Sun, Hermes, Wu, Zhai, Zhang, Ahmed, Aucar,
  Backhouse, Banerjee, Bao, Bogdanov, Bystrom, Chapoton, Chen, Chernyshov,
  Clifford, Cohen-Janes, Cui, Damour, Dattani, Dittmer, Ehlert, Eriksen,
  Evangelista, Ewing, Farahvash, Focke, Gao, Gasperich, Gillispie, Greiner,
  Hennefarth, Hermann, Hillenbrand, Huhtasalo, Ibrahim, Jangid, Javaremi,
  Jenkins, Jin, King, Kooi, Kurian, Larsson, Lau, Lee, Lehtola, Li, Li, Li, Li,
  Li, Lykhin, Mahajan, Mauger, del Mazo-Sevillano, Moussa, Nakano, Neufeld,
  Peng, Pham, Pinski, Pokhilko, Pu, Qian, Quiton, Schulze, Scott, Seal, Serna,
  Smith, Smyser, Stahl, Sun, Sung, Trushin, Upadhyay, Vo, Vogels, Wang, Wang,
  Wang, Wang, Wang, Williamson, Yang, Ye, Yeh, Yu, Yu, Yu, Zhang, Zhang, Zhang,
  Zhao, Zhou, Zhu, Zhu, Berkelbach, Gagliardi, Sharma, Sokolov, and
  Chan]{Sun2026}
Sun,~Q.; Hermes,~M.~R.; Wu,~X.; Zhai,~H.; Zhang,~X.; Ahmed,~A.~M.;
  Aucar,~J.~J.; Backhouse,~O.~J.; Banerjee,~S.; Bao,~P. \latin{et~al.}  The
  Python Simulations of Chemistry Framework: 10 Years of an Open-Source Quantum
  Chemistry Project. \emph{J. Chem. Phys.} \textbf{2026}, \emph{165},
  102502\relax
\mciteBstWouldAddEndPuncttrue
\mciteSetBstMidEndSepPunct{\mcitedefaultmidpunct}
{\mcitedefaultendpunct}{\mcitedefaultseppunct}\relax
\EndOfBibitem
\bibitem[Lehtola \latin{et~al.}(2018)Lehtola, Steigemann, Oliveira, and
  Marques]{Lehtola2018a}
Lehtola,~S.; Steigemann,~C.; Oliveira,~M. J.~T.; Marques,~M. A.~L. Recent
  Developments in Libxc — {A} Comprehensive Library of Functionals for
  Density Functional Theory. \emph{SoftwareX} \textbf{2018}, \emph{7},
  1--5\relax
\mciteBstWouldAddEndPuncttrue
\mciteSetBstMidEndSepPunct{\mcitedefaultmidpunct}
{\mcitedefaultendpunct}{\mcitedefaultseppunct}\relax
\EndOfBibitem
\bibitem[Not()]{Note-2}
{\texttt{PySCF}} at commit {\texttt{602f8b3}} with {\texttt{Libxc}}~7.1.2,
  \otr{} at commit {\texttt{09676d9}}, its interface to {\texttt{PySCF}} at
  commit {\texttt{552c58a}}, and our reproduction of the original ARH method at
  commit {\texttt{ea50a9b}}.\relax
\mciteBstWouldAddEndPunctfalse
\mciteSetBstMidEndSepPunct{\mcitedefaultmidpunct}
{}{\mcitedefaultseppunct}\relax
\EndOfBibitem
\bibitem[Almlöf \latin{et~al.}(1982)Almlöf, Faegri, and Korsell]{Almloef1982}
Almlöf,~J.; Faegri,~K.; Korsell,~K. Principles for a Direct {SCF} Approach to
  {LCAO}–{MO} Ab‐Initio Calculations. \emph{J. Comput. Chem.}
  \textbf{1982}, \emph{3}, 385--399\relax
\mciteBstWouldAddEndPuncttrue
\mciteSetBstMidEndSepPunct{\mcitedefaultmidpunct}
{\mcitedefaultendpunct}{\mcitedefaultseppunct}\relax
\EndOfBibitem
\bibitem[Van~Lenthe \latin{et~al.}(2006)Van~Lenthe, Zwaans, Van~Dam, and
  Guest]{VanLenthe2006}
Van~Lenthe,~J.~H.; Zwaans,~R.; Van~Dam,~H. J.~J.; Guest,~M.~F. Starting {SCF}
  Calculations by Superposition of Atomic Densities. \emph{J. Comput. Chem.}
  \textbf{2006}, \emph{27}, 926--932\relax
\mciteBstWouldAddEndPuncttrue
\mciteSetBstMidEndSepPunct{\mcitedefaultmidpunct}
{\mcitedefaultendpunct}{\mcitedefaultseppunct}\relax
\EndOfBibitem
\bibitem[Lehtola(2019)]{Lehtola2019}
Lehtola,~S. Assessment of Initial Guesses for Self-Consistent Field
  Calculations. Superposition of Atomic Potentials: Simple yet Efficient.
  \emph{J. Chem. Theory Comput.} \textbf{2019}, \emph{15}, 1593--1604\relax
\mciteBstWouldAddEndPuncttrue
\mciteSetBstMidEndSepPunct{\mcitedefaultmidpunct}
{\mcitedefaultendpunct}{\mcitedefaultseppunct}\relax
\EndOfBibitem
\bibitem[Becke(1988)]{Becke1988a}
Becke,~A.~D. A Multicenter Numerical Integration Scheme for Polyatomic
  Molecules. \emph{J. Chem. Phys.} \textbf{1988}, \emph{88}, 2547--2553\relax
\mciteBstWouldAddEndPuncttrue
\mciteSetBstMidEndSepPunct{\mcitedefaultmidpunct}
{\mcitedefaultendpunct}{\mcitedefaultseppunct}\relax
\EndOfBibitem
\bibitem[Treutler and Ahlrichs(1995)Treutler, and Ahlrichs]{Treutler1995}
Treutler,~O.; Ahlrichs,~R. Efficient Molecular Numerical Integration Schemes.
  \emph{J. Chem. Phys.} \textbf{1995}, \emph{102}, 346--354\relax
\mciteBstWouldAddEndPuncttrue
\mciteSetBstMidEndSepPunct{\mcitedefaultmidpunct}
{\mcitedefaultendpunct}{\mcitedefaultseppunct}\relax
\EndOfBibitem
\bibitem[Lebedev and Laikov(1999)Lebedev, and Laikov]{Lebedev1999}
Lebedev,~V.~I.; Laikov,~D.~N. A Quadrature Formula for the Sphere of the 131st
  Algebraic Order of Accuracy. \emph{Dokl. Akad. Nauk} \textbf{1999},
  \emph{366}, 741--745\relax
\mciteBstWouldAddEndPuncttrue
\mciteSetBstMidEndSepPunct{\mcitedefaultmidpunct}
{\mcitedefaultendpunct}{\mcitedefaultseppunct}\relax
\EndOfBibitem
\bibitem[Perdew \latin{et~al.}(1996)Perdew, Burke, and Ernzerhof]{Perdew1996}
Perdew,~J.~P.; Burke,~K.; Ernzerhof,~M. Generalized Gradient Approximation Made
  Simple. \emph{Phys. Rev. Lett.} \textbf{1996}, \emph{77}, 3865--3868\relax
\mciteBstWouldAddEndPuncttrue
\mciteSetBstMidEndSepPunct{\mcitedefaultmidpunct}
{\mcitedefaultendpunct}{\mcitedefaultseppunct}\relax
\EndOfBibitem
\bibitem[Perdew \latin{et~al.}(1997)Perdew, Burke, and Ernzerhof]{Perdew1997}
Perdew,~J.~P.; Burke,~K.; Ernzerhof,~M. Erratum: Generalized Gradient
  Approximation Made Simple. \emph{Phys. Rev. Lett.} \textbf{1997}, \emph{78},
  1396\relax
\mciteBstWouldAddEndPuncttrue
\mciteSetBstMidEndSepPunct{\mcitedefaultmidpunct}
{\mcitedefaultendpunct}{\mcitedefaultseppunct}\relax
\EndOfBibitem
\bibitem[Becke(1988)]{Becke1988}
Becke,~A.~D. Density-Functional Exchange-Energy Approximation with Correct
  Asymptotic Behavior. \emph{Phys. Rev. A} \textbf{1988}, \emph{38},
  3098--3100\relax
\mciteBstWouldAddEndPuncttrue
\mciteSetBstMidEndSepPunct{\mcitedefaultmidpunct}
{\mcitedefaultendpunct}{\mcitedefaultseppunct}\relax
\EndOfBibitem
\bibitem[Lee \latin{et~al.}(1988)Lee, Yang, and Parr]{Lee1988}
Lee,~C.; Yang,~W.; Parr,~R.~G. Development of the Colle-Salvetti
  Correlation-Energy Formula into a Functional of the Electron Density.
  \emph{Phys. Rev. B} \textbf{1988}, \emph{37}, 785--789\relax
\mciteBstWouldAddEndPuncttrue
\mciteSetBstMidEndSepPunct{\mcitedefaultmidpunct}
{\mcitedefaultendpunct}{\mcitedefaultseppunct}\relax
\EndOfBibitem
\bibitem[Vosko \latin{et~al.}(1980)Vosko, Wilk, and Nusair]{Vosko1980}
Vosko,~S.~H.; Wilk,~L.; Nusair,~M. Accurate Spin-Dependent Electron Liquid
  Correlation Energies for Local Spin Density Calculations: A Critical
  Analysis. \emph{Can. J. Phys.} \textbf{1980}, \emph{58}, 1200--1211\relax
\mciteBstWouldAddEndPuncttrue
\mciteSetBstMidEndSepPunct{\mcitedefaultmidpunct}
{\mcitedefaultendpunct}{\mcitedefaultseppunct}\relax
\EndOfBibitem
\bibitem[Becke(1993)]{Becke1993}
Becke,~A.~D. Density-Functional Thermochemistry. {III}. The Role of Exact
  Exchange. \emph{J. Chem. Phys.} \textbf{1993}, \emph{98}, 5648--5652\relax
\mciteBstWouldAddEndPuncttrue
\mciteSetBstMidEndSepPunct{\mcitedefaultmidpunct}
{\mcitedefaultendpunct}{\mcitedefaultseppunct}\relax
\EndOfBibitem
\bibitem[Stephens \latin{et~al.}(1994)Stephens, Devlin, Chabalowski, and
  Frisch]{Stephens1994}
Stephens,~P.~J.; Devlin,~F.~J.; Chabalowski,~C.~F.; Frisch,~M.~J. Ab Initio
  Calculation of Vibrational Absorption and Circular Dichroism Spectra Using
  Density Functional Force Fields. \emph{J. Phys. Chem.} \textbf{1994},
  \emph{98}, 11623--11627\relax
\mciteBstWouldAddEndPuncttrue
\mciteSetBstMidEndSepPunct{\mcitedefaultmidpunct}
{\mcitedefaultendpunct}{\mcitedefaultseppunct}\relax
\EndOfBibitem
\bibitem[Chai and Head-Gordon(2008)Chai, and Head-Gordon]{Chai2008}
Chai,~J.-D.; Head-Gordon,~M. Systematic Optimization of Long-Range Corrected
  Hybrid Density Functionals. \emph{J. Chem. Phys.} \textbf{2008}, \emph{128},
  084106\relax
\mciteBstWouldAddEndPuncttrue
\mciteSetBstMidEndSepPunct{\mcitedefaultmidpunct}
{\mcitedefaultendpunct}{\mcitedefaultseppunct}\relax
\EndOfBibitem
\bibitem[Kitajima \latin{et~al.}(1992)Kitajima, Fujisawa, Fujimoto, Morooka,
  Hashimoto, Kitagawa, Toriumi, Tatsumi, and Nakamura]{Kitajima1992}
Kitajima,~N.; Fujisawa,~K.; Fujimoto,~C.; Morooka,~Y.; Hashimoto,~S.;
  Kitagawa,~T.; Toriumi,~K.; Tatsumi,~K.; Nakamura,~A. A New Model for Dioxygen
  Binding in Hemocyanin. Synthesis, Characterization, and Molecular Structure
  of the $\mu$-$\eta^2{:}\eta^2$ Peroxo Dinuclear Copper({II}) Complexes,
  $[\mathrm{Cu}(\mathrm{HB}(3{,}5\text{-}\mathrm{R}_2\mathrm{pz})_3)]_2(\mathrm{O}_2)$
  ({R} = Isopropyl and {Ph}). \emph{J. Am. Chem. Soc.} \textbf{1992},
  \emph{114}, 1277--1291\relax
\mciteBstWouldAddEndPuncttrue
\mciteSetBstMidEndSepPunct{\mcitedefaultmidpunct}
{\mcitedefaultendpunct}{\mcitedefaultseppunct}\relax
\EndOfBibitem
\bibitem[Nguyen \latin{et~al.}(2005)Nguyen, Sutton, Brynda, Fettinger, Long,
  and Power]{Nguyen2005}
Nguyen,~T.; Sutton,~A.~D.; Brynda,~M.; Fettinger,~J.~C.; Long,~G.~J.;
  Power,~P.~P. Synthesis of a Stable Compound with Fivefold Bonding between Two
  Chromium({I}) Centers. \emph{Science} \textbf{2005}, \emph{310},
  844--847\relax
\mciteBstWouldAddEndPuncttrue
\mciteSetBstMidEndSepPunct{\mcitedefaultmidpunct}
{\mcitedefaultendpunct}{\mcitedefaultseppunct}\relax
\EndOfBibitem
\bibitem[Weigend and Ahlrichs(2005)Weigend, and Ahlrichs]{Weigend2005}
Weigend,~F.; Ahlrichs,~R. Balanced Basis Sets of Split Valence, Triple Zeta
  Valence and Quadruple Zeta Valence Quality for H to Rn: Design and Assessment
  of Accuracy. \emph{Phys. Chem. Chem. Phys.} \textbf{2005}, \emph{7},
  3297--3305\relax
\mciteBstWouldAddEndPuncttrue
\mciteSetBstMidEndSepPunct{\mcitedefaultmidpunct}
{\mcitedefaultendpunct}{\mcitedefaultseppunct}\relax
\EndOfBibitem
\bibitem[Weigend(2008)]{Weigend2008}
Weigend,~F. Hartree–Fock Exchange Fitting Basis Sets for H to Rn. \emph{J.
  Comput. Chem.} \textbf{2008}, \emph{29}, 167--175\relax
\mciteBstWouldAddEndPuncttrue
\mciteSetBstMidEndSepPunct{\mcitedefaultmidpunct}
{\mcitedefaultendpunct}{\mcitedefaultseppunct}\relax
\EndOfBibitem
\bibitem[Zerner and Hehenberger(1979)Zerner, and Hehenberger]{Zerner1979}
Zerner,~M.~C.; Hehenberger,~M. A Dynamical Damping Scheme for Converging
  Molecular {SCF} Calculations. \emph{Chem. Phys. Lett.} \textbf{1979},
  \emph{62}, 550--554\relax
\mciteBstWouldAddEndPuncttrue
\mciteSetBstMidEndSepPunct{\mcitedefaultmidpunct}
{\mcitedefaultendpunct}{\mcitedefaultseppunct}\relax
\EndOfBibitem
\bibitem[Neese(2025)]{Neese2025a}
Neese,~F. Software Update: The {ORCA} Program System—Version 6.0. \emph{Wiley
  Interdiscip. Rev.: Comput. Mol. Sci.} \textbf{2025}, \emph{15}, e70019\relax
\mciteBstWouldAddEndPuncttrue
\mciteSetBstMidEndSepPunct{\mcitedefaultmidpunct}
{\mcitedefaultendpunct}{\mcitedefaultseppunct}\relax
\EndOfBibitem
\bibitem[Saunders and Hillier(1973)Saunders, and Hillier]{Saunders1973}
Saunders,~V.~R.; Hillier,~I.~H. A ``{Level-Shifting}'' Method for Converging
  Closed Shell Hartree–Fock Wave Functions. \emph{Int. J. Quantum Chem.}
  \textbf{1973}, \emph{7}, 699--705\relax
\mciteBstWouldAddEndPuncttrue
\mciteSetBstMidEndSepPunct{\mcitedefaultmidpunct}
{\mcitedefaultendpunct}{\mcitedefaultseppunct}\relax
\EndOfBibitem
\bibitem[Guest and Saunders(1974)Guest, and Saunders]{Guest1974}
Guest,~M.~F.; Saunders,~V.~R. On Methods for Converging Open-Shell Hartree-Fock
  Wave-Functions. \emph{Mol. Phys.} \textbf{1974}, \emph{28}, 819--828\relax
\mciteBstWouldAddEndPuncttrue
\mciteSetBstMidEndSepPunct{\mcitedefaultmidpunct}
{\mcitedefaultendpunct}{\mcitedefaultseppunct}\relax
\EndOfBibitem
\bibitem[Hu and Yang(2010)Hu, and Yang]{Hu2010}
Hu,~X.; Yang,~W. Accelerating Self-Consistent Field Convergence with the
  Augmented Roothaan–Hall Energy Function. \emph{J. Chem. Phys.}
  \textbf{2010}, \emph{132}, 054109\relax
\mciteBstWouldAddEndPuncttrue
\mciteSetBstMidEndSepPunct{\mcitedefaultmidpunct}
{\mcitedefaultendpunct}{\mcitedefaultseppunct}\relax
\EndOfBibitem
\bibitem[Rabuck and Scuseria(1999)Rabuck, and Scuseria]{Rabuck1999}
Rabuck,~A.~D.; Scuseria,~G.~E. Improving Self-Consistent Field Convergence by
  Varying Occupation Numbers. \emph{J. Chem. Phys.} \textbf{1999}, \emph{110},
  695--700\relax
\mciteBstWouldAddEndPuncttrue
\mciteSetBstMidEndSepPunct{\mcitedefaultmidpunct}
{\mcitedefaultendpunct}{\mcitedefaultseppunct}\relax
\EndOfBibitem
\bibitem[Epifanovsky \latin{et~al.}(2021)Epifanovsky, Gilbert, Feng, Lee, Mao,
  Mardirossian, Pokhilko, White, Coons, Dempwolff, Gan, Hait, Horn, Jacobson,
  Kaliman, Kussmann, Lange, Lao, Levine, Liu, McKenzie, Morrison, Nanda,
  Plasser, Rehn, Vidal, You, Zhu, Alam, Albrecht, Aldossary, Alguire, Andersen,
  Athavale, Barton, Begam, Behn, Bellonzi, Bernard, Berquist, Burton, Carreras,
  Carter-Fenk, Chakraborty, Chien, Closser, Cofer-Shabica, Dasgupta,
  de~Wergifosse, Deng, Diedenhofen, Do, Ehlert, Fang, Fatehi, Feng, Friedhoff,
  Gayvert, Ge, Gidofalvi, Goldey, Gomes, González-Espinoza, Gulania, Gunina,
  Hanson-Heine, Harbach, Hauser, Herbst, Hernández~Vera, Hodecker, Holden,
  Houck, Huang, Hui, Huynh, Ivanov, Jász, Ji, Jiang, Kaduk, Kähler,
  Khistyaev, Kim, Kis, Klunzinger, Koczor-Benda, Koh, Kosenkov, Koulias,
  Kowalczyk, Krauter, Kue, Kunitsa, Kus, Ladjánszki, Landau, Lawler,
  Lefrancois, Lehtola, Li, Li, Liang, Liebenthal, Lin, Lin, Liu, Liu,
  Loipersberger, Luenser, Manjanath, Manohar, Mansoor, Manzer, Mao, Marenich,
  Markovich, Mason, Maurer, McLaughlin, Menger, Mewes, Mewes, Morgante,
  Mullinax, Oosterbaan, Paran, Paul, Paul, Pavošević, Pei, Prager, Proynov,
  Rák, Ramos-Cordoba, Rana, Rask, Rettig, Richard, Rob, Rossomme, Scheele,
  Scheurer, Schneider, Sergueev, Sharada, Skomorowski, Small, Stein, Su,
  Sundstrom, Tao, Thirman, Tornai, Tsuchimochi, Tubman, Veccham, Vydrov,
  Wenzel, Witte, Yamada, Yao, Yeganeh, Yost, Zech, Zhang, Zhang, Zhang, Zuev,
  Aspuru-Guzik, Bell, Besley, Bravaya, Brooks, Casanova, Chai, Coriani, Cramer,
  Cserey, DePrince, DiStasio, Dreuw, Dunietz, Furlani, Goddard,
  Hammes-Schiffer, Head-Gordon, Hehre, Hsu, Jagau, Jung, Klamt, Kong,
  Lambrecht, Liang, Mayhall, McCurdy, Neaton, Ochsenfeld, Parkhill, Peverati,
  Rassolov, Shao, Slipchenko, Stauch, Steele, Subotnik, Thom, Tkatchenko,
  Truhlar, Van~Voorhis, Wesolowski, Whaley, Woodcock, Zimmerman, Faraji, Gill,
  Head-Gordon, Herbert, and Krylov]{Epifanovsky2021}
Epifanovsky,~E.; Gilbert,~A. T.~B.; Feng,~X.; Lee,~J.; Mao,~Y.;
  Mardirossian,~N.; Pokhilko,~P.; White,~A.~F.; Coons,~M.~P.; Dempwolff,~A.~L.
  \latin{et~al.}  Software for the Frontiers of Quantum Chemistry: An Overview
  of Developments in the Q-Chem 5 Package. \emph{J. Chem. Phys.} \textbf{2021},
  \emph{155}, 084801\relax
\mciteBstWouldAddEndPuncttrue
\mciteSetBstMidEndSepPunct{\mcitedefaultmidpunct}
{\mcitedefaultendpunct}{\mcitedefaultseppunct}\relax
\EndOfBibitem
\bibitem[Dolan and Moré(2002)Dolan, and Moré]{Dolan2002}
Dolan,~E.~D.; Moré,~J.~J. Benchmarking Optimization Software with Performance
  Profiles. \emph{Math. Program.} \textbf{2002}, \emph{91}, 201--213\relax
\mciteBstWouldAddEndPuncttrue
\mciteSetBstMidEndSepPunct{\mcitedefaultmidpunct}
{\mcitedefaultendpunct}{\mcitedefaultseppunct}\relax
\EndOfBibitem
\bibitem[Sherrill \latin{et~al.}(1999)Sherrill, Lee, and
  Head-Gordon]{Sherrill1999}
Sherrill,~C.; Lee,~M.~S.; Head-Gordon,~M. On the Performance of Density
  Functional Theory for Symmetry-Breaking Problems. \emph{Chem. Phys. Lett.}
  \textbf{1999}, \emph{302}, 425--430\relax
\mciteBstWouldAddEndPuncttrue
\mciteSetBstMidEndSepPunct{\mcitedefaultmidpunct}
{\mcitedefaultendpunct}{\mcitedefaultseppunct}\relax
\EndOfBibitem
\bibitem[Burton and Wales(2021)Burton, and Wales]{Burton2021}
Burton,~H. G.~A.; Wales,~D.~J. Energy Landscapes for Electronic Structure.
  \emph{J. Chem. Theory Comput.} \textbf{2021}, \emph{17}, 151--169\relax
\mciteBstWouldAddEndPuncttrue
\mciteSetBstMidEndSepPunct{\mcitedefaultmidpunct}
{\mcitedefaultendpunct}{\mcitedefaultseppunct}\relax
\EndOfBibitem
\bibitem[Pillai \latin{et~al.}(2025)Pillai, Burton, and Wales]{Pillai2025}
Pillai,~Y.; Burton,~H. G.~A.; Wales,~D.~J. Effect of Exact Exchange on the
  Energy Landscape in Self-Consistent Field Theory. \emph{J. Chem. Theory
  Comput.} \textbf{2025}, \emph{21}, 1203--1212\relax
\mciteBstWouldAddEndPuncttrue
\mciteSetBstMidEndSepPunct{\mcitedefaultmidpunct}
{\mcitedefaultendpunct}{\mcitedefaultseppunct}\relax
\EndOfBibitem
\bibitem[Bach \latin{et~al.}(1994)Bach, Lieb, Loss, and Solovej]{Bach1994}
Bach,~V.; Lieb,~E.~H.; Loss,~M.; Solovej,~J.~P. There Are No Unfilled Shells in
  Unrestricted Hartree-Fock Theory. \emph{Phys. Rev. Lett.} \textbf{1994},
  \emph{72}, 2981--2983\relax
\mciteBstWouldAddEndPuncttrue
\mciteSetBstMidEndSepPunct{\mcitedefaultmidpunct}
{\mcitedefaultendpunct}{\mcitedefaultseppunct}\relax
\EndOfBibitem
\bibitem[Levi \latin{et~al.}(2020)Levi, Ivanov, and Jónsson]{Levi2020}
Levi,~G.; Ivanov,~A.~V.; Jónsson,~H. Variational Density Functional
  Calculations of Excited States Via Direct Optimization. \emph{J. Chem. Theory
  Comput.} \textbf{2020}, \emph{16}, 6968--6982\relax
\mciteBstWouldAddEndPuncttrue
\mciteSetBstMidEndSepPunct{\mcitedefaultmidpunct}
{\mcitedefaultendpunct}{\mcitedefaultseppunct}\relax
\EndOfBibitem
\bibitem[Ivanov \latin{et~al.}(2021)Ivanov, Levi, Jónsson, and
  Jónsson]{Ivanov2021}
Ivanov,~A.~V.; Levi,~G.; Jónsson,~E.~{\"O}.; Jónsson,~H. Method for
  Calculating Excited Electronic States Using Density Functionals and Direct
  Orbital Optimization with Real Space Grid or Plane-Wave Basis Set. \emph{J.
  Chem. Theory Comput.} \textbf{2021}, \emph{17}, 5034--5049\relax
\mciteBstWouldAddEndPuncttrue
\mciteSetBstMidEndSepPunct{\mcitedefaultmidpunct}
{\mcitedefaultendpunct}{\mcitedefaultseppunct}\relax
\EndOfBibitem
\bibitem[Schmerwitz \latin{et~al.}(2023)Schmerwitz, Levi, and
  Jónsson]{Schmerwitz2023}
Schmerwitz,~Y. L.~A.; Levi,~G.; Jónsson,~H. Calculations of Excited Electronic
  States by Converging on Saddle Points Using Generalized Mode Following.
  \emph{J. Chem. Theory Comput.} \textbf{2023}, \emph{19}, 3634--3651\relax
\mciteBstWouldAddEndPuncttrue
\mciteSetBstMidEndSepPunct{\mcitedefaultmidpunct}
{\mcitedefaultendpunct}{\mcitedefaultseppunct}\relax
\EndOfBibitem
\bibitem[Roos \latin{et~al.}(1980)Roos, Taylor, and Siegbahn]{Roos1980}
Roos,~B.~O.; Taylor,~P.~R.; Siegbahn,~P. E.~M. A Complete Active Space {SCF}
  Method ({CASSCF}) Using a Density Matrix Formulated Super-{CI} Approach.
  \emph{Chem. Phys.} \textbf{1980}, \emph{48}, 157--173\relax
\mciteBstWouldAddEndPuncttrue
\mciteSetBstMidEndSepPunct{\mcitedefaultmidpunct}
{\mcitedefaultendpunct}{\mcitedefaultseppunct}\relax
\EndOfBibitem
\bibitem[Kreplin \latin{et~al.}(2020)Kreplin, Knowles, and Werner]{Kreplin2020}
Kreplin,~D.~A.; Knowles,~P.~J.; Werner,~H.-J. {MCSCF} Optimization Revisited.
  {II}. Combined First- and Second-Order Orbital Optimization for Large
  Molecules. \emph{J. Chem. Phys.} \textbf{2020}, \emph{152}, 074102\relax
\mciteBstWouldAddEndPuncttrue
\mciteSetBstMidEndSepPunct{\mcitedefaultmidpunct}
{\mcitedefaultendpunct}{\mcitedefaultseppunct}\relax
\EndOfBibitem
\bibitem[Krylov \latin{et~al.}(1998)Krylov, Sherrill, Byrd, and
  Head-Gordon]{Krylov1998}
Krylov,~A.~I.; Sherrill,~C.~D.; Byrd,~E. F.~C.; Head-Gordon,~M. Size-Consistent
  Wave Functions for Nondynamical Correlation Energy: The Valence Active Space
  Optimized Orbital Coupled-Cluster Doubles Model. \emph{J. Chem. Phys.}
  \textbf{1998}, \emph{109}, 10669--10678\relax
\mciteBstWouldAddEndPuncttrue
\mciteSetBstMidEndSepPunct{\mcitedefaultmidpunct}
{\mcitedefaultendpunct}{\mcitedefaultseppunct}\relax
\EndOfBibitem
\bibitem[Lochan and Head-Gordon(2007)Lochan, and Head-Gordon]{Lochan2007}
Lochan,~R.~C.; Head-Gordon,~M. Orbital-Optimized Opposite-Spin Scaled
  Second-Order Correlation: An Economical Method to Improve the Description of
  Open-Shell Molecules. \emph{J. Chem. Phys.} \textbf{2007}, \emph{126},
  164101\relax
\mciteBstWouldAddEndPuncttrue
\mciteSetBstMidEndSepPunct{\mcitedefaultmidpunct}
{\mcitedefaultendpunct}{\mcitedefaultseppunct}\relax
\EndOfBibitem
\bibitem[Bozkaya \latin{et~al.}(2011)Bozkaya, Turney, Yamaguchi, Schaefer, and
  Sherrill]{Bozkaya2011}
Bozkaya,~U.; Turney,~J.~M.; Yamaguchi,~Y.; Schaefer,~H.~F.; Sherrill,~C.~D.
  Quadratically Convergent Algorithm for Orbital Optimization in the
  Orbital-Optimized Coupled-Cluster Doubles Method and in Orbital-Optimized
  Second-Order Møller-Plesset Perturbation Theory. \emph{J. Chem. Phys.}
  \textbf{2011}, \emph{135}, 104103\relax
\mciteBstWouldAddEndPuncttrue
\mciteSetBstMidEndSepPunct{\mcitedefaultmidpunct}
{\mcitedefaultendpunct}{\mcitedefaultseppunct}\relax
\EndOfBibitem
\bibitem[Ivanov \latin{et~al.}(2021)Ivanov, Jónsson, Vegge, and
  Jónsson]{Ivanov2021a}
Ivanov,~A.~V.; Jónsson,~E.~{\"O}.; Vegge,~T.; Jónsson,~H. Direct Energy
  Minimization Based on Exponential Transformation in Density Functional
  Calculations of Finite and Extended Systems. \emph{Comput. Phys. Commun.}
  \textbf{2021}, \emph{267}, 108047\relax
\mciteBstWouldAddEndPuncttrue
\mciteSetBstMidEndSepPunct{\mcitedefaultmidpunct}
{\mcitedefaultendpunct}{\mcitedefaultseppunct}\relax
\EndOfBibitem
\bibitem[Burton(2025)]{Burton2025}
Burton,~H. G.~A. Geometric Direct Minimization for Low-Spin Restricted
  Open-Shell Hartree–Fock Theory. \emph{J. Chem. Theory Comput.}
  \textbf{2025}, \emph{21}, 9444--9458\relax
\mciteBstWouldAddEndPuncttrue
\mciteSetBstMidEndSepPunct{\mcitedefaultmidpunct}
{\mcitedefaultendpunct}{\mcitedefaultseppunct}\relax
\EndOfBibitem
\bibitem[Sethio \latin{et~al.}(2024)Sethio, Azzopardi, Fdez.~Galván, and
  Lindh]{Sethio2024}
Sethio,~D.; Azzopardi,~E.; Fdez.~Galván,~I.; Lindh,~R. A Story of Three Levels
  of Sophistication in {SCF}/{KS}-{DFT} Orbital Optimization Procedures.
  \emph{J. Phys. Chem. A} \textbf{2024}, \emph{128}, 2472--2486\relax
\mciteBstWouldAddEndPuncttrue
\mciteSetBstMidEndSepPunct{\mcitedefaultmidpunct}
{\mcitedefaultendpunct}{\mcitedefaultseppunct}\relax
\EndOfBibitem
\bibitem[Fdez.~Galván \latin{et~al.}(2025)Fdez.~Galván, Weßling, and
  Lindh]{FdezGalvan2025}
Fdez.~Galván,~I.; Weßling,~D.; Lindh,~R. Accelerating {SCF} Orbital
  Optimization with {S-GEK/RVO}: Efficient Subspace Compression and Robust
  Convergence. \emph{J. Chem. Theory Comput.} \textbf{2025}, \emph{21},
  12674--12685\relax
\mciteBstWouldAddEndPuncttrue
\mciteSetBstMidEndSepPunct{\mcitedefaultmidpunct}
{\mcitedefaultendpunct}{\mcitedefaultseppunct}\relax
\EndOfBibitem
\bibitem[Gerratt and Mills(1968)Gerratt, and Mills]{Gerratt1968}
Gerratt,~J.; Mills,~I.~M. Force Constants and Dipole-Moment Derivatives of
  Molecules from Perturbed Hartree–Fock Calculations. I. \emph{J. Chem.
  Phys.} \textbf{1968}, \emph{49}, 1719--1729\relax
\mciteBstWouldAddEndPuncttrue
\mciteSetBstMidEndSepPunct{\mcitedefaultmidpunct}
{\mcitedefaultendpunct}{\mcitedefaultseppunct}\relax
\EndOfBibitem
\bibitem[Pople \latin{et~al.}(1979)Pople, Krishnan, Schlegel, and
  Binkley]{Pople1979}
Pople,~J.~A.; Krishnan,~R.; Schlegel,~H.~B.; Binkley,~J.~S. Derivative Studies
  in Hartree-Fock and Møller-Plesset Theories. \emph{Int. J. Quantum Chem.}
  \textbf{1979}, \emph{16}, 225--241\relax
\mciteBstWouldAddEndPuncttrue
\mciteSetBstMidEndSepPunct{\mcitedefaultmidpunct}
{\mcitedefaultendpunct}{\mcitedefaultseppunct}\relax
\EndOfBibitem
\bibitem[Handy and Schaefer(1984)Handy, and Schaefer]{Handy1984}
Handy,~N.~C.; Schaefer,~H.~F.,~III On the Evaluation of Analytic Energy
  Derivatives for Correlated Wave Functions. \emph{J. Chem. Phys.}
  \textbf{1984}, \emph{81}, 5031--5033\relax
\mciteBstWouldAddEndPuncttrue
\mciteSetBstMidEndSepPunct{\mcitedefaultmidpunct}
{\mcitedefaultendpunct}{\mcitedefaultseppunct}\relax
\EndOfBibitem
\bibitem[Smith \latin{et~al.}(2020)Smith, Burns, Simmonett, Parrish, Schieber,
  Galvelis, Kraus, Kruse, Di~Remigio, Alenaizan, James, Lehtola, Misiewicz,
  Scheurer, Shaw, Schriber, Xie, Glick, Sirianni, O’Brien, Waldrop, Kumar,
  Hohenstein, Pritchard, Brooks, Schaefer, Sokolov, Patkowski, DePrince,
  Bozkaya, King, Evangelista, Turney, Crawford, and Sherrill]{Smith2020}
Smith,~D. G.~A.; Burns,~L.~A.; Simmonett,~A.~C.; Parrish,~R.~M.;
  Schieber,~M.~C.; Galvelis,~R.; Kraus,~P.; Kruse,~H.; Di~Remigio,~R.;
  Alenaizan,~A. \latin{et~al.}  {PSI4} 1.4: Open-Source Software for
  High-Throughput Quantum Chemistry. \emph{J. Chem. Phys.} \textbf{2020},
  \emph{152}, 184108\relax
\mciteBstWouldAddEndPuncttrue
\mciteSetBstMidEndSepPunct{\mcitedefaultmidpunct}
{\mcitedefaultendpunct}{\mcitedefaultseppunct}\relax
\EndOfBibitem
\bibitem[Li \latin{et~al.}(2025)Li, Sun, Zhang, and Chan]{Li2025}
Li,~R.; Sun,~Q.; Zhang,~X.; Chan,~G. K.-L. Introducing {GPU} Acceleration into
  the Python-Based Simulations of Chemistry Framework. \emph{J. Phys. Chem. A}
  \textbf{2025}, \emph{129}, 1459--1468\relax
\mciteBstWouldAddEndPuncttrue
\mciteSetBstMidEndSepPunct{\mcitedefaultmidpunct}
{\mcitedefaultendpunct}{\mcitedefaultseppunct}\relax
\EndOfBibitem
\end{mcitethebibliography}
\end{document}